\documentclass[11pt]{article}

\usepackage[margin=1in]{geometry}
\usepackage{amsmath,amssymb}
\usepackage{graphicx}
\usepackage{booktabs}
\usepackage{multirow}
\usepackage{xcolor}
\usepackage{hyperref}
\hypersetup{colorlinks=true, linkcolor=blue!55!black, citecolor=blue!55!black, urlcolor=blue!55!black}
\usepackage[numbers,sort&compress]{natbib}
\usepackage{fontspec}
\usepackage{algorithm}
\usepackage{algpseudocode}
\usepackage{caption}
\usepackage{titlesec}
\titleformat{\section}{\large\bfseries}{\thesection}{0.6em}{}
\titleformat{\subsection}{\normalsize\bfseries}{\thesubsection}{0.6em}{}

\newcommand{\dd}{\mathrm{d}}

\title{\bfseries Virtual life from first principles and recursive self-improvement:\\ eight virtual organs as case studies}
\author{Wei Wu\\ Peking University\\ \texttt{ww20ya@163.com}}
\date{December 2026}

\begin{document}
\maketitle

\begin{abstract}
We build eight virtual organs and tissues---a ventricular cardiomyocyte, a hepatocyte, a tumour--immune co-culture, an intestinal epithelium, an alveolar niche, a pancreatic $\beta$-cell, an oocyte spindle and a neural stem cell---each from a first-principles physical law and each improved by 120 generations of verifier-gated recursive self-improvement (RSI). First principles set the hypothesis space: from charge balance, mass balance, kill/birth flux, paracellular conductance, loop gain, stimulus--secretion coupling, spindle mechanics and gene-regulatory priming we derive dimensionless groups, ratios and thresholds, and hand them to the search as candidate interaction genes. RSI then acts on a structured twin whose genome is a weight vector plus binary architecture genes: a 5-fold cross-validated verifier on the train+development pool scores every proposal, a verifier-guided sweep tests all inactive candidates each generation, a residual scan proposes terms from fitting residuals, and a held-out paired-bootstrap gate with label-permutation and leakage probes decides whether an improvement counts. Across 20{,}000 simulated scenarios and 811 candidate interaction genes (218 derived from first principles), the eight runs accept 50 gene additions, log 18 milestones and move mean held-out $R^2$ from 0.726 to 0.806 (range 0.618--0.953), with all eight organs clearing the gate at Tier~A (permutation false-pass rate 0.0, leakage probe clear). The milestones reveal a consistent RSI trajectory: the verifier-guided sweep and residual scan add most of the structural improvement in the first 2--7 generations, and the remaining generations refine or swap terms while the cross-validated score tracks the held-out score closely ($r=0.996$ across organs). We read every kept gene back in the language of the law it came from, and we trace how fixing a sign-projection bug and moving the verifier inside the loop changed the outcome from two Tier-B organs to eight Tier-A organs. All simulators, RSI logs, results and the live organ dashboard are openly available at \url{https://ww20hust.github.io/virtual-organ-atlas/} and \url{https://github.com/ww20hust/virtual-organ-atlas}.
\end{abstract}

\section{Introduction}

A virtual organ is a mechanistic simulator that turns a perturbation into a phenotype: a drug blocks a channel and the action potential prolongs, a meal pattern shifts hepatic triglyceride, a T-cell supply meets a checkpoint brake and a tumour escapes. The virtual-cell and digital-twin literature has made this program concrete: mechanistic models calibrated on molecular and physiological data now serve as \emph{in silico} test beds for preclinical decision-making \citep{virtualcell_review,qsp_io,qsp_ai}, world-model simulators are being built around cell-level biology \citep{vcworld}, and systematic benchmarks are beginning to rank perturbation-response predictors \citep{perturbation_benchmark}. The central difficulty is that a mechanistic simulator is only as good as the closure terms that connect its state variables to the phenotype of interest. When those terms are written by hand, domain insight enters through a narrow door; when they are learned by unconstrained regression, the equation loses its physical reading. The field needs a method that widens the door for first-principles reasoning and still returns a model whose every term can be read back in the language of the law it came from.

Two developments make such a method possible. The first is equation discovery with structured priors: sparse identification \citep{sindy}, symbolic regression \citep{pysr}, and language-model-driven equation search \citep{llmsr,physagent} show that a hypothesis space can be searched efficiently when candidates are drawn from physically motivated templates. The second is recursive self-improvement (RSI) driven by verifiers: an agent proposes modifications to its own model, a verifier scores each proposal, and the accepted modifications accumulate across generations. Recent work has demonstrated the ingredients in isolation---scientific discovery agents that use verifier-guided search \citep{coscientist}, coding agents that evolve programs against an evaluator \citep{alphaevolve}, self-referential agents that rewrite their own improvement operators \citep{godelagent}, multi-turn self-correction \citep{recursive_introspection}, test-time scaling with multiple verifiers \citep{multiagent_verify,testtime_compute}, and a review of RSI from bounded self-refinement to autonomous research loops \citep{rsi_review}. What has been missing is a controlled, multi-organ demonstration in which first-principles modelling and verifier-gated RSI act on the same object, and in which the improvement process itself is measured generation by generation.

This paper provides that demonstration on eight virtual organs and tissues: a ventricular cardiomyocyte, a hepatocyte, a tumour--immune co-culture, an intestinal epithelium, an alveolar niche, a pancreatic $\beta$-cell, an oocyte spindle and a neural stem cell. The eight systems span excitable membranes, metabolic pools, agent-based cell populations, barrier physiology, bistable feedback circuits, stimulus--secretion coupling, stochastic mechanochemistry and gene-regulatory fate choice. Each is grounded in its own literature: the O'Hara--Rudy ventricular model \citep{ord} and its drug-safety extensions \citep{cardio_stack,cardio_bpj}; hepatic lipid handling and inflammation \citep{hep_tox}; tumour--immune dynamics and T-cell exhaustion \citep{ti_jtb,ti_exhaustion}; pulmonary fibrosis signalling \citep{lung_il6}; the Magnus--Keizer $\beta$-cell model \citep{magnus_keizer} and its multiscale descendants \citep{beta_network,beta_multiscale}; oocyte ageing and aneuploidy \citep{oocyte_age,oocyte_variants}; and the gene-regulatory networks of cortical cell fate \citep{nsc_grn}. The modelling philosophy follows the call for holistic, physically grounded descriptions of complex biological systems \citep{holistic}: each organ is represented by its dominant conservation laws, fluxes and feedback loops, and the missing closure is what the RSI engine must supply.

Our approach rests on three commitments.

\textbf{First principles define the hypothesis space.} For each organ we state the governing principle (charge balance, mass balance, kill--birth balance, paracellular conductance, loop gain, stimulus--secretion coupling, spindle mechanics, regulatory priming), derive dimensionless groups and thresholds from it, and register every derived quantity and its products as a candidate interaction gene. Across the eight organs, 218 of 811 candidate genes come from this first-principles block, and the held-out gate keeps 19 of them among the 43 genes in the final architectures.

\textbf{RSI improves the closure.} A structured twin represents each organ as a linear prior plus weighted interaction genes. The genome is a weight vector with a binary gate on each gene. Over 120 generations, a verifier-gated RSI engine proposes candidate architectures, scores them with 5-fold cross-validated $R^2$ on the train+development pool, and accepts improvements. The operators are a verifier-guided sweep over every inactive gene, a residual scan that correlates candidate terms with the training residual, crossover, mutation and pruning. A held-out test split, touched once, decides whether the evolved twin passes a paired-bootstrap gate with permutation and leakage probes.

\textbf{The improvement process is an object of study.} We record every generation, every accepted move, every milestone and every operator, and we report the full engine development record across five complete rounds of eight organs. The record shows how a single sign-projection bug inflated the prior and compressed the apparent gain, how replacing a noisy development-split verifier with 5-fold CV stabilised selection, how the verifier-guided sweep converted noisy exploration into a monotone improvement schedule, and how re-parameterising the target and complexity penalty lifted the last two organs to Tier~A.

The main results are as follows. After 120 generations, mean held-out $R^2$ across eight organs rises from 0.726 (prior) to 0.806 (evolved), a mean $\Delta R^2$ of +0.081 (median +0.058); every organ clears the gate at Tier~A, with permutation false-pass rate 0.0, and 90\% of each organ's cross-validated gain is reached by generation 2--5. The eight runs accept 50 gene additions, log 18 milestones and finish with 43 active genes: 19 derived from first principles and 24 from the original product/hinge library. A verifier-guided sweep is the leading operator (32 of 50 accepted additions), followed by the residual scan (14). Cross-validated and held-out scores track each other closely ($r=0.996$ between CV gain and test $\Delta$). Read back in biophysical language, the kept genes recover the known control axes of each organ: transmural hERG-loss thresholds in the cardiomyocyte, diurnal nutrient load and oxidative/export capacity in the hepatocyte, T-cell supply against the checkpoint and antigen-down brakes in the tumour--immune niche, oxidative--cytotoxic co-stress in the gut, loop gain over damping in the alveolus, K$_{\mathrm{ATP}}$ openness at stimulatory glucose in the $\beta$-cell, ROS-coupled error correction in the oocyte and astrocytic Notch/Hes1 tone in the neural stem cell.

The remainder of the paper is organised as follows. Section~\ref{sec:fp} develops the first-principles modelling for each organ---principle, derivation, dimensionless variables and hypothesis library. Section~\ref{sec:engine} describes the RSI engine: the structured twin, the verifier, the operators and the held-out gate. Section~\ref{sec:results} reports the RSI improvement process organ by organ and in aggregate, the operator anatomy, and the engine development rounds. Section~\ref{sec:discussion} interprets the kept genes, compares the operators and states the scope and limitations of the present study. Section~\ref{sec:methods} gives full model, simulation and evaluation details. All code, data and the live organ dashboard are openly available (Section~\ref{sec:methods}).

\section{First-principles modelling: from law to hypothesis library}
\label{sec:fp}

\begin{figure}[t]
\centering
\includegraphics[width=\textwidth]{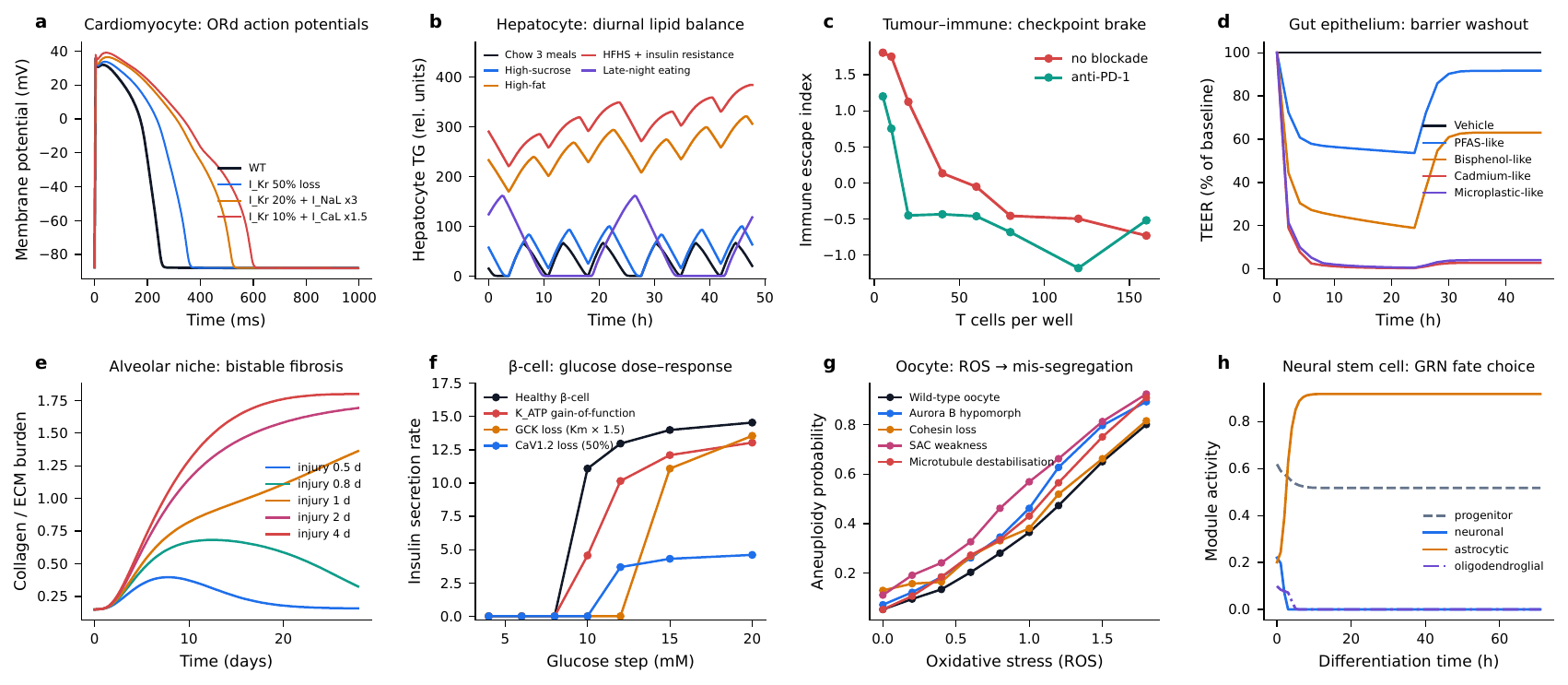}
\caption{Representative phenotypes of the eight virtual organs. (\textbf{a})~ORd ventricular action potentials under wild-type and channel-block conditions. (\textbf{b})~Hepatocyte triglyceride over the diurnal cycle for several diet patterns. (\textbf{c})~Tumour--immune escape index as a function of T-cell supply with and without PD-1 blockade. (\textbf{d})~Transepithelial electrical resistance (TEER) during exposure and washout for virtual chemicals. (\textbf{e})~Bistable collagen/ECM trajectories in the alveolar niche. (\textbf{f})~Glucose dose--response of insulin secretion in $\beta$-cells. (\textbf{g})~Aneuploidy probability against oxidative stress across five oocyte backgrounds. (\textbf{h})~Neural stem cell gene-regulatory module trajectories during fate choice.}
\label{fig:phenotypes}
\end{figure}

Each virtual organ starts from a physical statement that the system must obey. The statement is written as an equation; the equation is nondimensionalised; the resulting dimensionless groups and thresholds become candidate interaction genes in the library that the RSI engine searches. Table~\ref{tab:organs} summarises the eight systems and Fig.~\ref{fig:phenotypes} shows one representative phenotype per organ. This section gives the principle, the derivation and the reading for each organ in turn.

\begin{table}[t]
\centering
\caption{The eight virtual organ systems. Each simulator defines a perturbation library; the phenotype library is the ground truth for the structured twin. ``Axes'' counts the perturbation parameters sampled per scenario.}
\label{tab:organs}
\scriptsize
\setlength{\tabcolsep}{3pt}
\begin{tabular}{@{}clp{2.1cm}p{5.9cm}p{2.4cm}rrr@{}}
\toprule
\# & Organ & Model class & Simulator & Target & Scen. & Axes & Genes \\
\midrule
1 & \textbf{Cardiomyocyte} & ODE, 41 states & ORd ventricular myocyte; 15 channel/Ca multipliers; 3 cell types; 3 cycle lengths & $\log(1{+}$hazard$)$ & 1,800 & 18 & 219 \\
2 & \textbf{Hepatocyte} & ODE, 6 pools & Glucose, malonyl-CoA, TG droplet, ROS, fatty-acyl-CoA, VLDL; 17 diet/metabolic axes & $\log$ TG balance point & 1,200 & 17 & 68 \\
3 & \textbf{Tumour--immune} & Agent-based & 5 tumour states + CD8$^+$ T cells; 72 h co-culture; 16 input axes & immune-escape index & 3,000 & 16 & 85 \\
4 & \textbf{Gut epithelium} & ODE, 7 pools & Claudins, occludin, ZO-1, claudin-2, MLCK, ROS, viability; 24 h exposure + washout; 12 axes & $-\log$ TEER nadir & 2,400 & 12 & 56 \\
5 & \textbf{Alveolar niche} & ODE, 4 pools (bistable) & Injured epithelium, TGF-$\beta$, myofibroblasts, collagen; 28 d; 15 axes & $\log$ collagen burden & 3,600 & 15 & 99 \\
6 & \textbf{$\beta$-cell} & ODE, 9 states & Metabolic--electrical $\beta$-cell (Magnus--Keizer family) + biphasic exocytosis; 14 axes & secretion fitness & 2,400 & 14 & 91 \\
7 & \textbf{Oocyte spindle} & Hybrid ODE + state machine & Spindle mechanics + kinetochore attachment Markov chain (200 oocytes/condition); 19 axes & logit aneuploidy prob. & 2,400 & 19 & 99 \\
8 & \textbf{Neural stem cell} & ODE GRN, 4 modules & Progenitor/neuronal/astrocytic/oligodendroglial modules; 80 virtual cells; 15 axes & logit neuronal prob. & 3,200 & 15 & 94 \\
\midrule
\multicolumn{5}{@{}l}{Total} & 20{,}000 & 126 & 811 \\
\bottomrule
\end{tabular}
\end{table}

\subsection{Cardiomyocyte: charge balance and repolarisation reserve}

\textbf{Principle.} The membrane voltage is a capacitor,
\begin{equation}
C_m \frac{\dd V}{\dd t} = -\bigl(I_{\mathrm{Na}} + I_{\mathrm{NaL}} + I_{\mathrm{to}} + I_{\mathrm{CaL}} + I_{\mathrm{Kr}} + I_{\mathrm{Ks}} + I_{\mathrm{K1}} + I_{\mathrm{NaCa}} + I_{\mathrm{NaK}} + I_{\mathrm{pCa}} + I_{\mathrm{b}}\bigr).
\label{eq:cardio}
\end{equation}
An action potential ends when the integrated outward K$^+$ charge exceeds the inward charge that triggered it.

\textbf{Derivation.} Net repolarising conductance is $G_{\mathrm{repol}} = g_{\mathrm{Kr}} + g_{\mathrm{Ks}} + g_{\mathrm{K1}}$. Action-potential duration scales inversely with $G_{\mathrm{repol}}$, $\mathrm{APD} \approx Q / G_{\mathrm{repol}}$, so the physical variable is the inverse sum $1/\sum g_K$. Late Na$^+$ and Ca$^{2+}$ current arrive during the plateau; reactivation of $I_{\mathrm{CaL}}$ produces early after-depolarisations when the plateau is long, which is when repolarisation reserve is low. Transmural heterogeneity supplies the third element: M-cells have intrinsically weak $I_{\mathrm{Ks}}$ and endocardial cells stronger $I_{\mathrm{Ks}}$, so the same hERG loss acts on a smaller reserve in an M-cell. Calcium handling adds the balance of RyR2 leak against SERCA2a reuptake, giving the dimensionless ratio $\log_2(\text{RyR2/SERCA2a})$.

\textbf{Hypothesis library.} The 219 candidate genes are 174 original products, hinges and cell-type terms, 18 charge-balance terms (pairwise conductance products and repolarisation-reserve hinges at $g_{\mathrm{Kr}}$, $g_{\mathrm{Ks}}$ or $g_{\mathrm{K1}}$ below $-1.5$ $\log_2$, which is 35\% of nominal), 19 inverse-reserve terms ($1/\sum g_K$ alone and multiplied by M-cell or endocardial identity) and 8 M-cell threshold terms (steep hERG-loss hinges at $g_{\mathrm{Kr}} < -2.5$ and $< -1.5\;\log_2$ with their squares and $I_{\mathrm{CaL}}$ cross-terms).

\textbf{Reading.} The target is $\log(1+\text{hazard})$. The raw hazard index is heavy-tailed (mean 1.32, maximum 20) while the underlying physics is multiplicative, so the round-2 twin predicts on the log scale (mean 0.62, s.d. 0.59). The held-out gate keeps four terms, all transmural-hERG interactions: M-cell $\times$ hERG-loss hinge[$g_{\mathrm{Kr}} < -1.5$], M-cell $\times$ square[$g_{\mathrm{Kr}}$], $g_{\mathrm{Kr}} \times$ M-cell and M-cell $\times$ $I_{\mathrm{Kr}}$ share (Fig.~\ref{fig:firstprinciples}a, Table~\ref{tab:kept}). Against the library: 86\% of high-hazard cases (hazard $>5$) have $I_{\mathrm{Kr}}$ below 35\% of nominal; $\log(1+\text{hazard})$ correlates with log total repolarising conductance at $r=-0.58$; at moderate hERG loss ($g_{\mathrm{Kr}}$ between $-1.5$ and $-1\;\log_2$) M-cells average hazard 4.9 against 0.69 in endocardial and 1.35 in epicardial cells; and at severe hERG loss ($g_{\mathrm{Kr}} < -2.5\;\log_2$) 94\% of M-cells fail to repolarise, against 17\% of endocardial and 34\% of epicardial cells. The repolarisation-failure tail is a threshold event in M-cells, and the hinge and square terms encode exactly that threshold.

\subsection{Hepatocyte: diurnal mass balance of triglyceride}

\textbf{Principle.} Hepatic triglyceride is a mass-balance pool,
\begin{equation}
\frac{\dd\,\mathrm{TG}}{\dd t} = \underbrace{J_{\mathrm{DNL}} + J_{\mathrm{FFA}} + J_{\mathrm{lipo}}}_{\text{esterification}} - \underbrace{J_{\beta\text{-ox}}}_{\text{oxidation}} - \underbrace{J_{\mathrm{VLDL}}}_{\text{export}},
\label{eq:hep}
\end{equation}
and the day-3 balance point is where production integrates to clearance over the diurnal nutrient cycle.

\textbf{Derivation.} De-novo lipogenesis is a product of four capacities, $J_{\mathrm{DNL}} \propto \text{SREBP-1c} \times \text{ChREBP} \times \text{ACC} \times \text{FAS}$, so its logarithm is the additive lipogenic drive. The lipogenic--oxidative balance is the ratio $\mathrm{DNL}/\mathrm{CPT1}$. Malonyl-CoA (ACC) inhibits CPT1, the Randle switch, so the malonyl-CoA brake enters fatty-acid oxidation non-additively. VLDL export saturates at a bounded capacity, so the excess of DNL over VLDL is trapped as TG and the bottleneck ratio $\mathrm{DNL}/\mathrm{VLDL}$ is a natural variable. The daily load integral is meals $\times$ meal load; a compressed eating window or late phase concentrates that load into a shorter insulin-free interval, which gives the chrononutrition terms.

\textbf{Hypothesis library.} The 68 candidate genes are 45 pairwise products of meal rhythm, FFA, insulin sensitivity, SREBP/ChREBP and $\beta$-oxidation/export capacities, and 23 first-principles terms: log DNL capacity, $\log(\mathrm{DNL}/\mathrm{CPT1})$, $\log(\mathrm{DNL}/\mathrm{VLDL})$, carbohydrate load / insulin sensitivity, the HFHS triple load, late-eating $\times$ meal load, meals $\times$ compressed window, FFA exposure integral, the malonyl-CoA brake on CPT1, and hinges at FFA $>0.55$ and meal load $>12$.

\textbf{Reading.} The gate keeps seven terms: meals $\times$ meal size, meals $\times$ CPT1 capacity, eating window $\times$ VLDL export, the HFHS triple load (meals $\times$ load $\times$ FFA, $-0.56$), the hyperinsulinaemic SREBP-1c drive (insulin $\times$ sensitivity $\times$ SREBP, $+0.14$) and the quadratic FFA and meal-size loads. The first-principles block supplies the first term accepted (HFHS triple load, generation 1), the composite that enters at generation 39 (hyperinsulinaemic drive) and two of the seven final genes. The dominant control is the diurnal load integrated over meals, its interaction with oxidative and export capacity, and hyperinsulinaemic drive on top. Meal number and meal size enter the load integral multiplicatively, and the product meals $\times$ meal size enters the architecture at generation 3.

\subsection{Tumour--immune co-culture: kill--birth flux and the checkpoint brake}

\textbf{Principle.} Net tumour growth is proliferation minus killing. The killing flux per tumour cell is
\begin{equation}
J_{\mathrm{kill}} = \frac{(\mathrm{E}:\mathrm{T}) \times \text{avidity} \times \text{antigen} \times \text{MHC-I} \times (1 - \text{exhaustion})}{(1 + \text{PD-L1 brake})(1 + \text{TGF-}\beta)}.
\label{eq:ti}
\end{equation}
Escape occurs when killing falls below proliferation across the state composition.

\textbf{Derivation.} Killing is proportional to the local effector-to-target ratio and saturates in T-cell excess: $J_{\mathrm{kill}} \propto T \times \text{avidity}/(1+T/50)$. PD-1/PD-L1 engagement divides killing by $(1 + k\,\text{PD-L1})$, and anti-PD-1 blockade multiplies the brake by $(1 - 0.92\,\text{block})$, so the natural brake variable is $\text{PD-L1}\times(1-\text{block})$. Recognition is antigen-presence $\times$ MHC-I; the antigen-down and MHC-low states are both recognition failure. The escape-prone composition is a weighted sum of immunosuppressive, antigen-down, mesenchymal and stem fractions, $0.9 f_{\mathrm{imm}} + 0.8 f_{\mathrm{agdown}} + 0.5 f_{\mathrm{mes}} + 0.3 f_{\mathrm{stem}}$. Killing releases IFN-$\gamma$, which raises PD-L1, closing a negative feedback loop.

\textbf{Hypothesis library.} The 85 candidate genes are 62 pairwise products of T-cell quality, checkpoint tone, tumour burden and composition, and 23 first-principles terms: the effector:target ratio, saturating killing capacity, the checkpoint brake, the brake:recognition ratio, escape-prone composition, the triple checkpoint (imm $\times$ agdown $\times$ mes), antigen-down $\times$ PD-L1 and peak-killing hinges.

\textbf{Reading.} The gate keeps eight terms: the brake:recognition ratio and the peak-killing hinge ($T \times \text{avidity} \times \text{ag} \times \text{MHC}$, $-0.99$) from the first-principles block; T cells $\times$ PD-L1, T cells $\times$ antigen-down fraction, blockade $\times$ PD-L1, blockade $\times$ antigen-down, PD-L1 $\times$ antigen-down and avidity $\times$ exhaustion rate. Escape is governed jointly by T-cell supply and the two recognition--brake axes, checkpoint tone and antigen loss. The evolved twin ranks 27 state-combination niches in the same order as a fresh agent-based re-test ($\rho=0.951$).

\subsection{Gut epithelium: paracellular conductance and insult load}

\textbf{Principle.} TEER is set by the paracellular conductance of the tight junction,
\begin{equation}
R_{\mathrm{par}} = R_{\mathrm{base}} \cdot \mathrm{Via} \cdot \frac{\mathrm{Cldn}\cdot \mathrm{Occ}\cdot \sqrt{\mathrm{ZO\text{-}1}}}{1 + \alpha\,\mathrm{Cldn2}},
\label{eq:gut}
\end{equation}
and each chemical perturbs a pool; the barrier fails when the summed insult load exceeds the junctional reserve.

\textbf{Derivation.} The ROS pool obeys $\dd\,\mathrm{ROS}/\dd t = k_{\mathrm{ros}}\cdot\text{potency}\cdot E - \text{clearance}\cdot \mathrm{ROS}$, so its quasi-steady load is $L_{\mathrm{ROS}} = E \cdot \text{ROS-potency}/\text{clearance}$; the MLCK pool behaves identically, $L_{\mathrm{MLCK}} \propto E \cdot \text{MLCK-potency}$. Claudin-2 is induced by stress ($0.5\,\mathrm{MLCK} + 0.5\,\mathrm{ROS}$) and opens a cation pore, giving $L_{\mathrm{pore}} \propto E \cdot \text{pore-induction}$. Cytotoxic death is Hill-like in exposure, $E^2/(1+0.15E^2)$, which gives the mitigated exposure $E/(1+0.15E^2)$. The four loads form the axes of a stress tensor, and barrier loss follows from their sum and cross terms.

\textbf{Hypothesis library.} The 56 candidate genes are 32 pairwise mode-of-action products, squared-exposure and hinge terms, and 24 first-principles terms: $L_{\mathrm{ROS}}$, $L_{\mathrm{MLCK}}$, $L_{\mathrm{pore}}$, $L_{\mathrm{cytotoxic}}$, the mitigated exposure, the ROS:clearance ratio, ROS $\times$ MLCK load, ROS $\times$ cytotoxic load, total insult load, and antioxidant-failure and lethal-regime hinges.

\textbf{Reading.} The gate keeps five terms: two first-principles co-stress terms (ROS load $\times$ cytotoxic load and ROS load $\times$ square[$E$]) and three library terms ($\log c \times$ cytotoxicity, $\log^2 c$, and $c \times$ ROS $\times$ MLCK). Barrier loss is driven by oxidative stress amplified by cytotoxicity and by the steep concentration dependence of the insult. The evolved twin reproduces the virtual-chemical screening rank across all 2{,}400 chemicals (Spearman $\rho=0.953$; test $\rho=0.955$).

\subsection{Alveolar niche: loop gain, damping and bistability}

\textbf{Principle.} The alveolar niche is a feedback circuit: injury $\to$ injured epithelium $E$ $\to$ TGF-$\beta$ $T$ $\to$ myofibroblasts $M$ $\to$ collagen $C$ $\to$ stiffness $s(C)$ $\to$ $M$ (mechanotransduction), plus autocrine $M \to$ latent TGF-$\beta \to T$. Fibrosis self-sustains when the loop gain exceeds damping.

\textbf{Derivation.} A perturbation in $M$ is amplified around the cycle by latent-activation $\times$ (TGF-$\beta \to$ myofibroblast gain) $\times$ ECM deposition; its logarithm is the natural amplification variable. The negative arm is myofibroblast apoptosis $\times$ TGF-$\beta$ clearance, so the dimensionless stability variable is the ratio loop gain / damping. The stiffness switch $s(C) = C^2/(K^2+C^2)$ is a Hill-2 threshold on collagen, and stiffness $\times$ ECM deposition is the slower positive loop that makes the state bistable. Injury decays exponentially with time constant equal to the injury duration, so total exposure is the integral $D = \text{injury}\cdot(1 - e^{-\text{dur}})$; TGF-$\beta$ tone is a production:clearance ratio.

\textbf{Hypothesis library.} The 99 candidate genes are 74 pairwise products of the circuit parameters, injury $\times$ duration and dose terms, and 25 first-principles terms: log loop gain, log stiffness-loop gain, epithelial and senescent TGF drives, the TGF production:clearance ratio, log damping, the ECM turnover ratio, the injury dose integral, the loop-gain/damping ratio, and hinges on sustained injury, senescence, autocrine gain, apoptosis and clearance.

\textbf{Reading.} The gate keeps three terms: the loop-gain/damping ratio ($+0.62$), the ECM turnover ratio deposit/degradation ($+0.47$) and $\log(\text{injury duration})$ ($+0.46$). Fibrosis becomes irreversible when loop gain crosses damping and the ECM turnover ratio exceeds one; the bistable attractor is a property of the circuit's gain structure, and exposure duration sets how far the circuit is pushed.

\subsection{Pancreatic $\beta$-cell: stimulus--secretion coupling}

\textbf{Principle.} Stimulus--secretion coupling proceeds in four physical steps:
\begin{align}
\mathrm{ATP}(G) &= 0.55 + \mathrm{ATP}_{\max}\frac{G^3}{G^3+K_m^3},\qquad
k_{\mathrm{open}} = \frac{1}{1+(\mathrm{ATP}/\mathrm{IC}_{50})^3},\nonumber\\
J_{\mathrm{Ca}} &\propto \frac{g_{\mathrm{CaV}}}{g_{\mathrm{Kdr}} + g_{\mathrm{KCa}} + g_{\mathrm{KATP}}\,k_{\mathrm{open}}},
\label{eq:beta}
\end{align}
together with exocytosis $= \mathrm{RRP}_{\max} \times \text{potentiation} \times \text{Ca}^{2+}\text{-Hill}$ plus reserve recruitment.

\textbf{Derivation.} The glucokinase threshold is the glucose step measured in $K_m$ units, $G_{\mathrm{step}}/K_m$. A $\beta$-cell responds when the ATP fold $\mathrm{ATP}(G_{\mathrm{step}}) - \mathrm{ATP}(G_{\mathrm{base}})$ pushes ATP above the K$_{\mathrm{ATP}}$ IC$_{50}$, giving the hinge $\mathrm{ATP}_\infty(G_{\mathrm{step}}) > \mathrm{IC}_{50}$. Closure drive is $1 - k_{\mathrm{open}}$, and the effective Ca$^{2+}$ influx capacity is $g_{\mathrm{CaV}}\times(1-k_{\mathrm{open}})$. Excitability is the conductance ratio $g_{\mathrm{CaV}}/(g_{\mathrm{Kdr}} + g_{\mathrm{KCa}})$, with the opposing K$^+$ conductance setting depolarisation. Secretory gain factorises into readily-releasable pool $\times$ potentiation $\times$ reserve recruitment, and the second phase adds metabolic reserve.

\textbf{Hypothesis library.} The 91 candidate genes are 66 pairwise products of 11 channel, metabolic and granule parameters, the original GCK threshold terms ($G_{\mathrm{step}}/K_m$, hinges at $G_{\mathrm{step}} > K_m$ and $K_m > 9$ mM), and 25 first-principles terms: ATP fold, $\mathrm{ATP}_\infty(G_{\mathrm{step}})$, K$_{\mathrm{ATP}}$ open fraction, closure drive, excitability ratio, opposing K$^+$ conductance, $g_{\mathrm{CaV}}\times$ closure drive, hinge[$\mathrm{ATP}_\infty > \mathrm{IC}_{50}$], secretory gain and metabolic reserve.

\textbf{Reading.} The gate keeps five terms: the K$_{\mathrm{ATP}}$ open fraction at stimulatory glucose (first principles, $-0.62$) and four couplings of K$_{\mathrm{ATP}}$ conductance and ATP sensitivity with the metabolic and electrical axes: $g_{\mathrm{KATP}}\times\mathrm{ATP}_{\max}$ ($+0.89$), $g_{\mathrm{KATP}}\times\mathrm{IC}_{50}$ ($-0.98$), $g_{\mathrm{KATP}}\times G_{\mathrm{step}}$ ($+0.52$) and $g_{\mathrm{KCa}}\times\mathrm{Ca\ pump}$ ($+0.30$). Excitability is set by how far the K$_{\mathrm{ATP}}$ pool is open at stimulatory glucose and how strongly it is pulled shut by ATP capacity and ATP sensitivity. The evolved twin predicts the glucose-responder phenotype on held-out $\beta$-cells with AUROC 0.900.

\subsection{Oocyte spindle: mechanochemical error load against correction}

\textbf{Principle.} Spindle mechanics and a stochastic kinetochore attachment state machine act together. Microtubule mass is
\begin{equation}
M = \frac{\mathrm{mt}_0\cdot\text{nuc}}{1 + \mathrm{cata}\cdot(0.35 + 0.75\,\mathrm{ROS}) + 0.25\,\mathrm{ROS}^2},
\label{eq:oocyte}
\end{equation}
length $L$ is set by Eg5 against dynein, and tension is $\tau = f(M)f(L)\cdot\text{cohesin}\cdot(1-0.22\,\mathrm{ROS})(1+\text{tension\_gain})$. Aneuploidy arises when the error load exceeds error correction before SAC release.

\textbf{Derivation.} Merotelic errors arise at rate $k_{\mathrm{mero}}(0.5+L)(0.5+0.9\,\mathrm{ROS})$ and syntelic errors at $k_{\mathrm{syn}}(0.6+0.5\,\mathrm{ROS})$; their sum is the error-generation flux. Aurora B correction is $k_{\mathrm{corr}}\cdot\text{Aurora}\cdot(1-0.18\,\mathrm{ROS})$, so the dimensionless risk variable is the error-load/correction ratio. ROS enters quadratically through catastrophe and linearly through every error rate, with hinges at $\mathrm{ROS}>0.8$ and $\mathrm{ROS}>1.2$. Cohesion and the SAC are two independent surveillance layers, so $\mathrm{SAC}\times\text{cohesin}$ is total surveillance.

\textbf{Hypothesis library.} The 99 candidate genes are 74 pairwise products of 12 mechanochemical parameters, ROS$^4$-regularised polynomials and ROS $\times$ cohesin/sac/aurora/cata/nuc terms, and 25 first-principles terms: microtubule destabilisation by ROS (catastrophe load), bipolarity ratio, $\log(\mathrm{eg5}/\mathrm{dynein})$, tension index, error-correction capacity, merotelic error load, $\log(\text{error load}/\text{correction})$, $\mathrm{SAC}\times\text{cohesin}$, and hinges on high ROS, SAC weakness and cohesin loss.

\textbf{Reading.} The prior is strong (held-out $R^2$ 0.938): aneuploidy is close to a smooth function of oxidative stress on the spindle. The gate keeps six terms, all carrying ROS into the error-correction machinery: microtubule destabilisation by ROS ($+0.44$), syntelic error rate $\times$ ROS ($+0.27$), ROS $\times$ nucleation ($-0.27$), biorientation rate $\times$ nucleation ($+0.18$), ROS $\times$ cohesin ($+0.17$) and error-correction collapse under ROS ($+0.16$). The evolved twin predicts per-condition aneuploidy with held-out $R^2$ 0.953 and calibrated probabilities (Brier 0.0031, ECE 0.0237).

\subsection{Neural stem cell: regulatory priming and cross-inhibition}

\textbf{Principle.} A four-module gene-regulatory network (P: progenitor Sox2/Hes1/Pax6; N: neuronal Neurog2/NeuroD1/Tbr1; A: astrocytic Sox9/Nfia/Gfap; O: oligodendroglial Olig2/Sox10) with Hill-2 self-activation, morphogen priming and winner-take-all cross-inhibition decides cell fate.

\textbf{Derivation.} Neurogenic priming is $u_N = 0.8\,\mathrm{Wnt} + 0.5\,\mathrm{FGF} + 0.08 - 0.30\,\mathrm{Notch}/(0.6+\mathrm{Notch})$, where the Notch term is saturating (Hes1). Astrocytic priming is $u_A = 0.8\,\mathrm{Notch} + 0.55\,\mathrm{BMP4} + 0.36\,\mathrm{IL\text{-}6} + 0.2\,\mathrm{TH} + 0.04$ and oligodendroglial priming is $u_O = 0.8\,\mathrm{Shh} + 0.18\,\mathrm{FGF} + 0.04$. The fate decision is a difference of drives ($u_N - u_A$, $u_N - u_O$), and transcription-factor dosage multiplies each module's regulatory output, so TF dominance $\mathrm{tf}_{\mathrm{neuro}}/(\mathrm{tf}_{\mathrm{neuro}}+\mathrm{tf}_{\mathrm{astro}}+\mathrm{tf}_{\mathrm{oligo}})$ is the natural dosage variable. A pro-neural regime is the threshold crossing $0.8\,\mathrm{Wnt}+0.5\,\mathrm{FGF}-0.30\,\mathrm{Notch}/(0.6+\mathrm{Notch})>0.6$; neuronal synergy is $\mathrm{Wnt}\times\mathrm{FGF}\times\mathrm{tf}_{\mathrm{neuro}}$, astrocytic synergy is $\mathrm{Notch}\times\mathrm{BMP}\times\mathrm{IL\text{-}6}$.

\textbf{Hypothesis library.} The 94 candidate genes are 66 pairwise products of the 11 morphogen and TF dimensions and 28 first-principles terms: the four module-priming drives, their differences, Notch inhibition saturation, the pro-neural hinge, TF dominance and neuro:astro ratio, triads, and TF-dosage switches above $0.5\;\log_2$.

\textbf{Reading.} The gate keeps five terms: astrocytic TF dosage $\times$ Notch ($+0.85$, Hes1-dependent astrogliogenesis, first principles) and four morphogen--TF couplings: BMP4 $\times$ neurogenic TF ($-0.51$), Shh $\times$ astrocytic TF ($+0.48$), neurogenic $\times$ astrocytic TF ($-0.39$) and astrocytic $\times$ oligodendroglial TF ($+0.24$). Neuronal fate is governed by the balance of astrocytic Notch/Hes1 signalling against neurogenic TF dosage and by cross-inhibition between the neurogenic and astrocytic modules. The target is the logit of neuron probability, which is nearly bimodal in the simulator; in probability space the twin reaches held-out Brier 0.054 and ECE 0.067.

\subsection{Across the eight organs}

\begin{figure}[t]
\centering
\includegraphics[width=\textwidth]{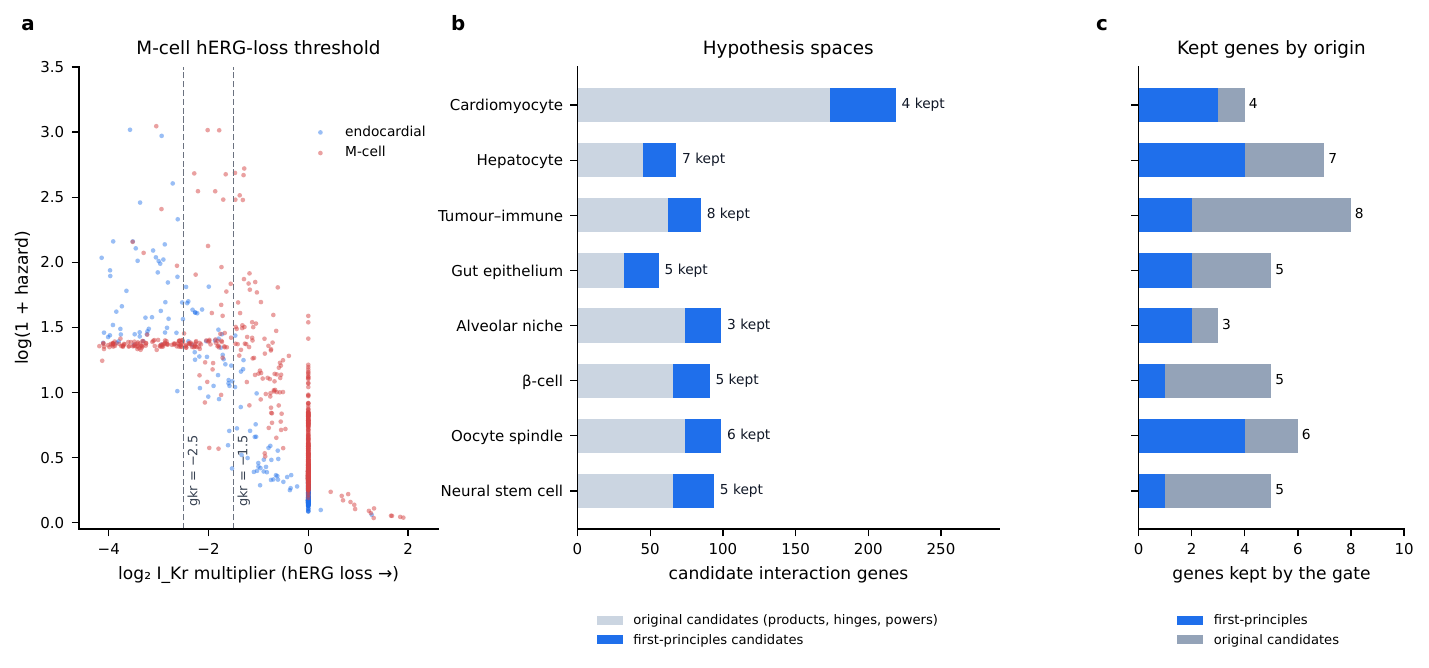}
\caption{First-principles hypothesis spaces. (\textbf{a})~$\log(1+\text{hazard})$ against the $\log_2$ $I_{\mathrm{Kr}}$ multiplier for endocardial cells (blue) and M-cells (red); dashed vertical lines mark the thresholds $g_{\mathrm{Kr}}=-1.5$ and $-2.5\;\log_2$ used by the M-cell hinge genes. (\textbf{b})~Candidate interaction genes per organ, split into original product/hinge candidates and first-principles candidates; labels give the number of genes kept. (\textbf{c})~Genes kept by the held-out gate, split by origin.}
\label{fig:firstprinciples}
\end{figure}

Figure~\ref{fig:firstprinciples} summarises the hypothesis spaces. Panel~b gives the composition of each library: the first-principles block contributes 45, 23, 23, 24, 25, 25, 25 and 28 candidates to the cardiomyocyte, hepatocyte, tumour--immune, gut, alveolar, $\beta$-cell, oocyte and neural stem cell libraries, 27\% of the 811 genes overall. Panel~c shows that the gate keeps 19 first-principles genes among the 43 final genes (44\%), a higher retention rate than the original product/hinge library (8.7\% of first-principles candidates kept, against 4.0\% of original candidates). Panel~a displays the M-cell hERG-loss threshold that the cardiomyocyte hinge terms encode: endocardial and M-cell cells separate sharply across the $-1.5$ and $-2.5\;\log_2$ lines.

\begin{table*}[t]
\centering
\caption{Interaction genes kept by the held-out gate, with standardised weights (sign indicates the direction of the interaction effect on the phenotype). Genes are written as product terms in the dimensionless quantities derived in Section~\ref{sec:fp}; threshold hinges use $\log_2$ multiplier units.}
\label{tab:kept}
\footnotesize
\setlength{\tabcolsep}{4pt}
\begin{tabular}{@{}p{2.2cm}p{14.1cm}@{}}
\toprule
Organ & Genes kept (standardised weight) \\
\midrule
\textbf{Cardiomyocyte} & M-cell $\times$ hERG-loss hinge[$g_{Kr}<-1.5$] (-0.74); M-cell $\times$ square[$g_{Kr}$] (+0.47); $g_{Kr}\times$ M-cell (-0.23); M-cell $\times$ $I_{Kr}$ share (+0.15) \\[2pt]
\textbf{Hepatocyte} & HFHS triple load (meals $\times$ load $\times$ FFA) (-0.56); square[basal FFA] (-0.48); meals $\times$ CPT1 capacity (+0.43); square[meal size] (-0.42); meals $\times$ meal size (+0.38); hyperinsulinaemic SREBP-1c drive (+0.14); eating window $\times$ VLDL export (+0.13) \\[2pt]
\textbf{Tumour--immune} & peak-killing hinge ($T\times$avidity$\times$ag$\times$MHC) (-0.99); T cells $\times$ antigen-down fraction (+0.32); PD-1 blockade $\times$ PD-L1 (-0.25); brake : recognition ratio (-0.21); PD-1 blockade $\times$ antigen-down (+0.20); T cells $\times$ baseline PD-L1 (+0.14); PD-L1 $\times$ antigen-down fraction (-0.13); avidity $\times$ exhaustion rate (+0.12) \\[2pt]
\textbf{Gut epithelium} & $\log^2 c$ (+0.34); $\log c\times$ cytotoxicity (+0.18); ROS load $\times$ cytotoxic load (+0.18); ROS load $\times$ square[$E$] (+0.13); $c\times$ ROS $\times$ MLCK (+0.07) \\[2pt]
\textbf{Alveolar niche} & loop gain / damping ratio (+0.62); ECM turnover ratio (deposit/degradation) (+0.47); $\log$(injury duration) (+0.46) \\[2pt]
\textbf{$\beta$-cell} & $g_{K,ATP}\times$ K$_{ATP}$ ATP sensitivity (-0.98); $g_{K,ATP}\times$ ATP$_{max}$ (+0.89); K$_{ATP}$ open fraction at stimulatory glucose (-0.62); $g_{K,ATP}\times$ glucose step (+0.52); $g_{K,Ca}\times$ Ca$^{2+}$ pump (+0.30) \\[2pt]
\textbf{Oocyte spindle} & MT destabilisation by ROS (catastrophe load) (+0.44); syntelic error rate $\times$ ROS (+0.27); ROS $\times$ nucleation (-0.27); biorientation rate $\times$ nucleation (+0.18); ROS $\times$ cohesin (+0.17); error-correction collapse under ROS (+0.16) \\[2pt]
\textbf{Neural stem cell} & astrocytic TF $\times$ Notch (Hes1) (+0.85); BMP4 $\times$ neurogenic TF (-0.51); Shh $\times$ astrocytic TF (+0.48); neurogenic $\times$ astrocytic TF (-0.39); astrocytic $\times$ oligodendroglial TF (+0.24) \\[2pt]
\bottomrule
\end{tabular}
\end{table*}

\section{The verifier-gated RSI engine}
\label{sec:engine}

\subsection{Structured virtual-organ twin}

Each organ is represented by a structured twin whose genome has a continuous and a discrete part,
\begin{equation}
\hat\eta(x) = b + \sum_{k=1}^{p} w_k\, z_k(x) + \sum_{j=1}^{q} g_j\, v_j\, u_j(x),
\label{eq:twin}
\end{equation}
where $z_k$ are standardised main-effect features (the perturbation axes of the organ), $u_j$ are standardised candidate interaction terms (the hypothesis library of Section~\ref{sec:fp}), $w_k$ and $v_j$ are weights, $g_j \in \{0,1\}$ are binary architecture genes, and $\hat\eta$ is the predicted phenotype (or the logit of a phenotype probability). Main-effect weights carry sign priors on the axes whose direction is fixed by physiology; the sign is enforced by projection after every mutation, so the search stays inside the physically admissible orthant. The prior genome has $g=0$ (a sign-constrained linear model, ridge $\lambda=10^{-2}$), and the RSI engine evolves the gene set $g$ and the weights $(b, w, v)$ together.

The genome is deliberately small and readable: four to eight active interaction genes in the final architectures. Every accepted gene is a named product, ratio, hinge or square of physical quantities, and its weight is directly interpretable as the strength and direction of an interaction effect on the phenotype.

\subsection{The RSI loop}

Algorithm~\ref{alg:rsi} gives the loop. The calibration pool (70\% of each library: a train split and a development split) is divided into five folds by a fixed shuffled fold assignment. Because the verifier is the mean held-out-fold $R^2$ of the closed-form ridge refit, model selection happens at the level of architecture genes and remains immune to the noise of a single small development split. For each candidate gene set the ridge penalty is chosen by an inner sweep over $\lambda \in \{10^{-3}, 10^{-2}, 10^{-1}, 1\}$. The fitness of a proposal is
\begin{equation}
\mathcal{F}(g) = \widehat{R}^2_{\mathrm{CV}}(g) - \gamma\,|g|,
\label{eq:fitness}
\end{equation}
where $|g|$ is the number of active genes and $\gamma=0.003$ is the complexity penalty ($\gamma=0.001$ for the oocyte, whose attainable gain is small near the noise ceiling). The held-out test split (30\%) is opened once, after the loop terminates, for the gate.

\begin{algorithm}[p]\small
\caption{Verifier-gated recursive self-improvement of a virtual-organ twin}
\label{alg:rsi}
\begin{algorithmic}[1]
\Require calibration data $\mathcal{D}_{\mathrm{cal}} = \mathcal{D}_{\mathrm{train}}\cup\mathcal{D}_{\mathrm{dev}}$; untouched test set $\mathcal{D}_{\mathrm{test}}$; prior genome $(g_0,\theta_0)$ with $g_0=0$; library $\{u_j\}_{j=1}^q$; generations $T=120$; candidates per generation $C=28$; archive size $A=8$; $\gamma$; temperatures $\sigma_0=0.22$, decay $0.985$, reheat period 40
\State partition $\mathcal{D}_{\mathrm{cal}}$ into $K=5$ folds; $\mathcal{A}\gets\{(g_0,\theta_0)\}$; archive of elites
\State $\mathrm{best}\gets(g_0,\theta_0)$; $\mathrm{fit}(g)\gets \widehat{R}^2_{\mathrm{CV}}(g) - \gamma|g|$ with ridge chosen by inner sweep
\For{$t = 1,\dots,T$}
  \State $\sigma\gets \sigma_0\cdot 0.985^{\,t \bmod 40}$
  \Statex \quad\textbf{Verifier-guided sweep} (every generation)
  \For{each inactive gene $j$ with $g_j=0$}
    \State evaluate $\mathrm{fit}(g\cup\{j\})$ by 5-fold CV on $\mathcal{D}_{\mathrm{cal}}$
  \EndFor
  \If{the best addition improves $\mathrm{fit}(\mathrm{best})$ by $>10^{-4}$}
    \State accept it, refit on $\mathcal{D}_{\mathrm{train}}$; log operator \texttt{verifier\_sweep}
  \EndIf
  \For{each active gene $j$ with $g_j=1$}
    \If{$\mathrm{fit}(g\setminus\{j\}) > \mathrm{fit}(\mathrm{best}) + 10^{-4}$}
      \State drop it; log operator \texttt{prune}
    \EndIf
  \EndFor
  \Statex \quad\textbf{Population step} ($C=28$ candidates)
  \For{$c=1,\dots,C$}
    \If{$c=1$ with probability 0.35: \textbf{residual scan} over the top-3 elites}
      \State for each elite, rank inactive terms by $|\mathrm{corr}(u_j, r_{\mathrm{train}})|$; try the top two; refit; register if $\mathrm{fit} > \mathrm{fit}(\mathrm{best}) + 10^{-4}$
    \ElsIf{$c=2$ with probability 0.06: \textbf{crossover}}
      \State recombine the gene sets of two of the top-6 elites; refit; register if improving
    \Else
      \State pick a parent from the top-4 elites; \textbf{mutate}: structure move (25\%: swap one active for one inactive; else add or drop a gene) or weight jitter (gene toggle 16\%, bias 12\%, main 24\%, all 22\%, interaction 26\%); refit by ridge; accept if $\mathrm{fit}$ exceeds both parent and best
    \EndIf
  \EndFor
  \State refit $\mathrm{best}$ on $\mathcal{D}_{\mathrm{train}}$; update archive and $\mathrm{best}$
  \State record generation $t$; if $\widehat{R}^2_{\mathrm{CV}}(\mathrm{best})$ rises by $\ge 0.01$ above the last milestone, log a milestone (★)
\EndFor
\Statex \quad\textbf{Held-out gate} (once, after the loop)
\State build a 40-member bootstrap ensemble of $\mathrm{best}$ on $\mathcal{D}_{\mathrm{train}}$; predict $\mathcal{D}_{\mathrm{test}}$ for evolved and prior
\State paired bootstrap over per-scenario losses (2{,}000 resamples): accept if the 95\% CI of the loss difference lies above zero
\State permutation probe (120 label shuffles) and leakage probe (refit on shuffled training labels)
\State assign tier from gate significance, probes, and held-out $R^2$ (or AUROC)
\end{algorithmic}
\end{algorithm}

\subsection{Operators}

The engine interleaves four operators. The \emph{verifier-guided sweep} evaluates every inactive candidate gene with the verifier itself, added to the current best structure, and accepts the single best improving addition; it then tries dropping each active gene and simplifies whenever the verifier stays level or improves. Because the verifier is 5-fold CV, this sweep is a best-first forward selection over the whole hypothesis library and is the operator that converts domain hypotheses directly into architecture. The \emph{residual scan} is an orthogonal-matching-pursuit step: for each of the top-3 elites it computes the correlation of every inactive term with the training residual, tries the top two terms, refits and registers any improvement; it is the operator that lets the search escape a locally optimal gene set. \emph{Crossover} recombines the gene sets of two elites and refits. \emph{Mutation} picks a parent from the top-4 elites and either changes structure (swap, add, drop) or jitters the weights, followed by a closed-form ridge refit. A pure refit of the best structure closes each generation. The simulated-annealing temperature $\sigma$ decays with factor 0.985 and is reheated every 40 generations.

\subsection{Held-out gate and probes}

The gate is a paired bootstrap \citep{bootstrap} over per-scenario squared-error differences between the evolved and prior predictions on the test split: $\Delta R^2$ is the mean loss difference divided by $\mathrm{Var}(y_{\mathrm{test}})$, and the improvement is accepted when the 95\% bootstrap interval of the loss difference lies above zero. Two probes test the gate itself. Under the \emph{label-permutation probe} the test labels are shuffled 120 times and the gate is re-run on the point predictions; under the \emph{leakage probe} the evolved structure is refitted on shuffled training labels and scored on the real test labels, flagging any structure that still beats the prior by more than 0.05 $R^2$ (0.03 for classifiers). Tier~A requires a significant gate, a held-out gain above 0.01, both probes passing, and an evolved $R^2 \ge 0.60$ (or AUROC $\ge 0.80$ for classifiers); Tier~B is the same with $R^2 < 0.60$; Tier~C is a positive gate without the gain threshold; Tier~D is everything else. Section~\ref{sec:results} shows that the gate is discriminative: an earlier engine round with an inflated prior placed cardiomyocyte, oocyte and neural stem cell in Tier~C, and the final engine places all eight organs in Tier~A.

\section{The RSI improvement process}
\label{sec:results}

\subsection{Overall outcome}

Table~\ref{tab:results} reports the held-out result of the final engine round (R2d) for all eight organs. Mean held-out $R^2$ rises from 0.726 to 0.806, a mean gain of $+0.081$ (median $+0.058$), with every organ's paired-bootstrap interval above zero. The two largest gains occur where the prior leaves the most structure unexplained: the gut epithelium moves from 0.677 to 0.934 ($+0.257$, 95\% CI [0.186, 0.349]) and the tumour--immune co-culture from 0.637 to 0.754 ($+0.116$, [0.093, 0.142]). The smallest gain occurs where the prior is already close to the achievable ceiling: the oocyte spindle moves from 0.938 to 0.953 ($+0.015$, [0.009, 0.022]). All eight organs are Tier~A. The label-permutation probe passes in 0 of 120 shuffles for every organ (false-pass rate 0.0), and the leakage probe is clear for every organ (leakage $\Delta$ between $-0.89$ and $-0.43$, well below the 0.05 flag threshold). Between 57\% and 80\% of test scenarios have lower squared error under the evolved twin than under the prior.

Auxiliary readouts confirm that the improvement carries over to the tasks the twins are meant to serve. The cardiomyocyte twin classifies arrhythmogenic scenarios with AUROC 0.991 (prior 0.993), the alveolar twin classifies self-sustaining fibrosis with AUROC 0.958, and the $\beta$-cell twin classifies glucose responders with AUROC 0.900. The tumour--immune twin reproduces the ranking of 27 state-combination niches from a fresh agent-based re-test with Spearman $\rho=0.951$, the gut twin reproduces the 2{,}400-chemical screening rank with $\rho=0.953$ ($\rho=0.955$ on test), and the classifier twins are calibrated in probability space (oocyte Brier 0.0031, ECE 0.0237; neural stem cell Brier 0.054, ECE 0.067). The 40-member bootstrap ensemble produces narrow prediction intervals whose 90\% coverage is 0.13--0.36 across the regression organs, a measure of parametric uncertainty conditional on the selected architecture.

\begin{table}[t]
\centering
\caption{Held-out performance after 120 verifier-gated RSI generations. All values are computed on the untouched test split (30\% of each library). $\Delta R^2$ is the paired difference between evolved twin and prior; the 95\% interval is the paired bootstrap over per-scenario squared-error differences, rescaled to $R^2$ units by dividing by $\mathrm{Var}(y_{\mathrm{test}})$. Columns 2--3 are $R^2$ in the first row and are carried over for every organ; ``★'' counts milestones (a rise of $\ge 0.01$ in cross-validated $R^2$ over the previous milestone). Readout: arrhythmogenic AUROC (cardiomyocyte), niche ranking Spearman $\rho$ (tumour--immune), screening $\rho$ (gut), self-sustaining AUROC (alveolus), responder AUROC ($\beta$-cell), Brier score (oocyte, neural stem cell).}
\label{tab:results}
\footnotesize
\setlength{\tabcolsep}{3pt}
\begin{tabular}{@{}lrrrrcrccc@{}}
\toprule
Organ & Prior & Evolved & $\Delta R^2$ & 95\% CI & RMSE & Genes & ★ & Tier & Readout \\
\midrule
Cardiomyocyte & 0.793 & \textbf{0.872} & +0.079 & [0.046, 0.118] & 0.26$\to$0.20 & 4 & 2 & \textbf{A} & AUROC 0.991 \\
Hepatocyte & 0.812 & \textbf{0.849} & +0.037 & [0.020, 0.055] & 0.65$\to$0.58 & 7 & 3 & \textbf{A} & --- \\
Tumour--immune & 0.637 & \textbf{0.754} & +0.116 & [0.093, 0.142] & 0.71$\to$0.58 & 8 & 4 & \textbf{A} & niche $\rho$ 0.951 \\
Gut epithelium & 0.677 & \textbf{0.934} & +0.257 & [0.186, 0.349] & 0.33$\to$0.15 & 5 & 3 & \textbf{A} & screening $\rho$ 0.953 \\
Alveolar niche & 0.697 & \textbf{0.731} & +0.034 & [0.022, 0.046] & 0.84$\to$0.79 & 3 & 1 & \textbf{A} & AUROC 0.958 \\
$\beta$-cell & 0.658 & \textbf{0.741} & +0.083 & [0.042, 0.118] & 0.66$\to$0.58 & 5 & 2 & \textbf{A} & AUROC 0.900 \\
Oocyte spindle & 0.938 & \textbf{0.953} & +0.015 & [0.009, 0.022] & 0.47$\to$0.41 & 6 & 1 & \textbf{A} & Brier 0.0031 \\
Neural stem cell & 0.594 & \textbf{0.618} & +0.024 & [0.012, 0.037] & 2.52$\to$2.44 & 5 & 2 & \textbf{A} & Brier 0.054 \\
\midrule
\multicolumn{2}{@{}l}{Mean} & 0.806 & +0.081 & & & 5.4 & 2.3 & 8A & \\
\bottomrule
\end{tabular}
\end{table}

\subsection{Trajectories: where the gain comes from}

\begin{figure}[t]
\centering
\includegraphics[width=\textwidth]{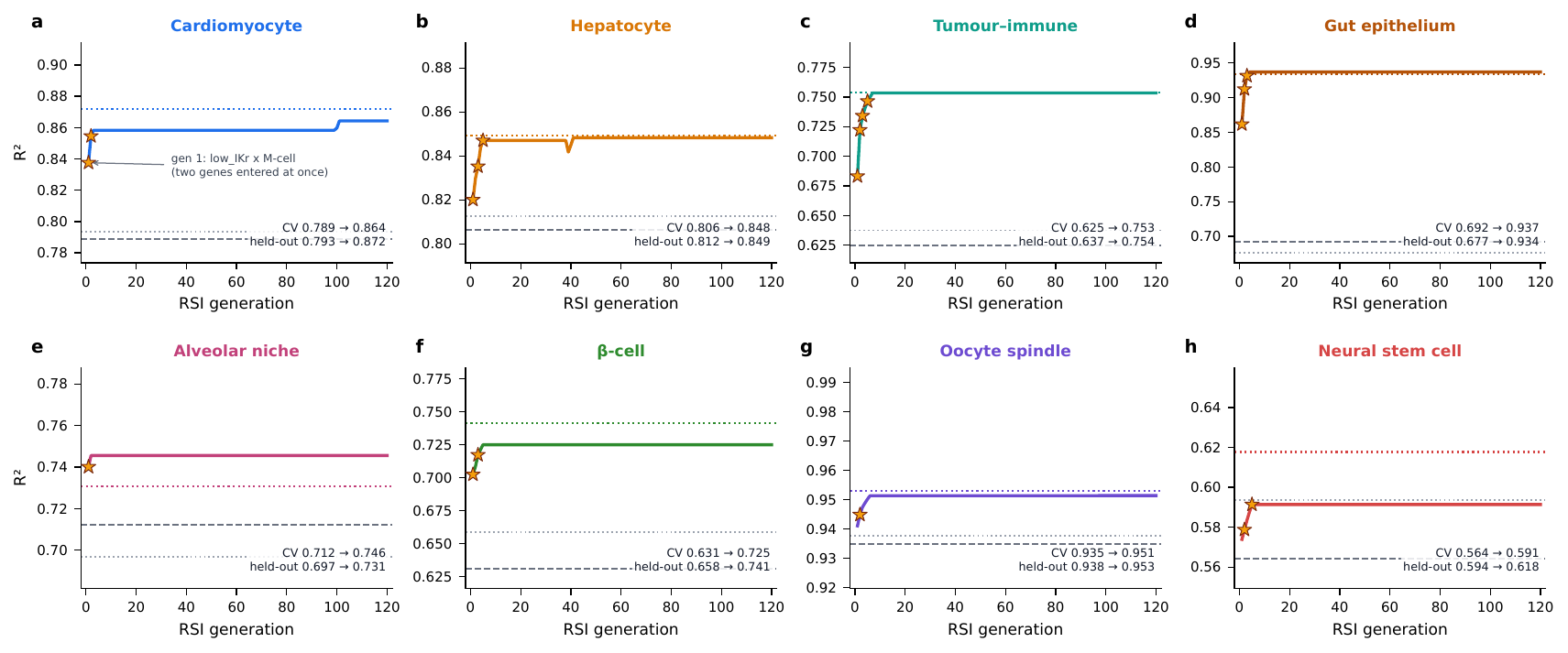}
\caption{RSI trajectories for the eight organs. Solid curve: best 5-fold cross-validated $R^2$ on the calibration pool at each generation. Dashed grey: prior cross-validated score. ★: milestones ($\ge 0.01$ CV gain over the previous milestone). Dotted lines: held-out prior and evolved $R^2$. The inset in each panel gives the final cross-validated and held-out scores. (\textbf{a})~Cardiomyocyte: the annotation marks generation 1, where the residual scan accepted two genes at once.}
\label{fig:trajectories}
\end{figure}

Figure~\ref{fig:trajectories} shows the cross-validated $R^2$ of the best genome at every generation for all eight organs, with milestones (★, a rise of at least 0.01 over the previous milestone) and the prior and evolved held-out scores marked. Every trajectory has the same shape: a steep rise in the first generations, then a long plateau during which the engine keeps probing and occasionally improves the architecture. The first generation alone accounts for 33--84\% of the total cross-validated gain; 90\% of the gain is reached by generation 5 in every organ, and by generation 7 the tumour--immune and oocyte runs have reached 100\% of their final score. The remaining generations contribute refinements in the third decimal place, but those refinements are what separate a good architecture from the best architecture the library supports.

\subsection{Organ-by-organ narrative}

\textbf{Cardiomyocyte.} Generation 1 is dramatic: the residual scan over the prior linear structure correlates candidate terms with the training residual and finds two M-cell hERG-loss interactions at once, the low-$I_{\mathrm{Kr}} \times $ M-cell product and the steep hinge M-cell $\times$ hERG-loss[$g_{\mathrm{Kr}}<-2.5\;\log_2$], lifting CV $R^2$ from 0.789 to 0.838 ($+0.049$, ★). Generation 2 prunes the steep hinge in favour of the softer M-cell $\times$ hERG-loss hinge[$g_{\mathrm{Kr}}<-1.5$], which covers a wider range of loss and adds a further $+0.017$ (★, CV 0.855). Generation 3 adds M-cell $\times$ square[$g_{\mathrm{Kr}}$] by verifier sweep (CV 0.858). The run then plateaus until generation 100, when a gene swap replaces the low-$I_{\mathrm{Kr}} \times$ M-cell product with the cleaner $g_{\mathrm{Kr}} \times $ M-cell product; generation 101 adds M-cell $\times$ $I_{\mathrm{Kr}}$ share by verifier sweep (CV 0.864). The final architecture has four genes, all transmural-hERG terms, and the final accepted sweep is a late verification that the architecture is complete at the library level.

\textbf{Hepatocyte.} The verifier sweep adds the HFHS triple load at generation 1 (CV 0.820, $+0.014$, ★). Generation 2 runs the residual scan and adds eating window $\times$ VLDL export and square[basal FFA] (CV 0.830). Generation 3 adds meals $\times$ meal size (CV 0.835, ★) and generation 4 adds, by residual scan, meals $\times$ CPT1 capacity and insulin sensitivity $\times$ SREBP gain (CV 0.844). Generation 5 adds basal FFA $\times$ VLDL export (CV 0.847, ★). At generation 39 a gene swap replaces three terms (eating window $\times$ VLDL export, basal FFA $\times$ VLDL export and insulin sensitivity $\times$ SREBP gain) with the single composite hyperinsulinaemic SREBP-1c drive (insulin $\times$ sensitivity $\times$ SREBP); the raw CV score dips by 0.0053, and the fitness, which charges $\gamma=0.003$ per gene, rises because five genes replace seven. The verifier sweep then re-adds the composite's two missing partners, square[meal size] at generation 40 and eating window $\times$ VLDL export at generation 41, which restores and exceeds the earlier score (CV 0.848). This is the complexity penalty working as intended: a single physically meaningful composite term replaces three pairwise surrogates, and the sweep rebuilds the residual structure around it.

\textbf{Tumour--immune.} This run is the clearest case of residual scanning powering the early rise. Generation 1 adds T cells $\times$ antigen-down fraction together with the saturating killing capacity $T\times\text{avidity}/(1+T/50)$ (CV 0.683, $+0.058$, ★). Generation 2 adds T cells $\times$ baseline PD-L1 and the log peak-killing hinge $T\times\text{avidity}\times\text{ag}\times\text{MHC}$ (CV 0.722, $+0.039$, ★). Generations 3--7 are five consecutive verifier-sweep additions, PD-1 blockade $\times$ antigen-down (CV 0.734, ★), the brake:recognition ratio (CV 0.741), PD-1 blockade $\times$ PD-L1 (CV 0.746, ★ at generation 5), avidity $\times$ exhaustion rate (CV 0.750) and PD-L1 $\times$ antigen-down (CV 0.753). The architecture is complete after seven generations with eight genes; the remaining 113 generations produce no further accepted structure.

\textbf{Gut epithelium.} Generation 1 is the single largest step in the whole study: the verifier sweep adds ROS load $\times$ cytotoxic load, lifting CV from 0.692 to 0.862 ($+0.170$, ★). Generation 2 adds $\log^2 c$ (CV 0.912, $+0.051$, ★) and generation 3 adds $c\times\text{ROS}\times\text{MLCK}$ by residual scan together with $\log c \times$ cytotoxicity (CV 0.932, $+0.019$, ★). Generation 4 adds ROS load $\times$ square[$E$] (CV 0.937). Five genes capture the phenotype, and the gain is robust across concentration regimes: on test slices of high, mid and low concentration, held-out $R^2$ moves from 0.615 to 0.909, $-1.957$ to 0.608 and $-21.98$ to $-2.03$, respectively.

\textbf{Alveolar niche.} Generation 1's residual scan adds $\log(\text{injury duration})$ and the loop-gain/damping ratio (CV 0.740, $+0.028$, ★). Generation 2's verifier sweep adds the ECM turnover ratio (CV 0.746). Three genes, each a dimensionless group from Section~\ref{sec:fp}, complete the architecture by generation 2. The twin's self-sustaining classification reaches AUROC 0.958, and its intervention breakpoints (the last effective day of autocrine blockade, myofibroblast apoptosis and MMP degradation at day 16; TGF-$\beta$ clearance at 15.5; epithelial TGF-$\beta$ block at 2.5) reflect the loop-gain and turnover terms.

\textbf{$\beta$-cell.} All five genes enter by verifier sweep in consecutive generations: the K$_{\mathrm{ATP}}$ open fraction at stimulatory glucose (CV 0.703, $+0.071$, ★), $g_{\mathrm{KATP}}\times\mathrm{ATP}_{\max}$ (CV 0.709), $g_{\mathrm{KATP}}\times\mathrm{IC}_{50}$ (CV 0.717, ★), $g_{\mathrm{KATP}}\times G_{\mathrm{step}}$ (CV 0.721) and $g_{\mathrm{KCa}}\times\mathrm{Ca\ pump}$ (CV 0.725). The first gene is a first-principles threshold variable, and the next three are couplings of the same K$_{\mathrm{ATP}}$ conductance to the metabolic axes, so the sweep traces a single physical mechanism across generations.

\textbf{Oocyte spindle.} The prior is already high (CV 0.935), and the sweep delivers six small additions in six consecutive generations: ROS $\times$ nucleation (CV 0.941), microtubule destabilisation by ROS (CV 0.945, ★, $+0.0101$), syntelic error rate $\times$ ROS (CV 0.948), ROS $\times$ cohesin (CV 0.949), biorientation rate $\times$ nucleation (CV 0.950) and ROS $\times$ $k_{\mathrm{corr}}$ (CV 0.951). At generation 97 a refit-and-add move replaces ROS $\times$ $k_{\mathrm{corr}}$ with the composite error-correction collapse term $\text{aurora}\times k_{\mathrm{corr}}\times(1-0.18\,\text{ros})$ (CV 0.9514), a first-principles gene that brings the nonlinear ROS dependence of correction into the architecture. The complexity penalty for this organ is lowered to $\gamma=0.001$ because the total attainable gain is 0.0166 and a penalty of 0.003 per gene would reject five of the six true additions.

\textbf{Neural stem cell.} The sweep adds one gene per generation for five generations: neurogenic $\times$ astrocytic TF (CV 0.574), astrocytic $\times$ oligodendroglial TF (CV 0.579, ★, $+0.0143$), astrocytic TF $\times$ Notch (CV 0.584), BMP4 $\times$ neurogenic TF (CV 0.588) and Shh $\times$ astrocytic TF (CV 0.591, ★, $+0.0126$). The sweep order is physically sensible: cross-inhibition between modules arrives first, then the Notch/Hes1--astrocytic dose term, then the morphogen--TF couplings. Held-out $R^2$ is 0.618, a lower absolute value that reflects the near-bimodal logit target.

\subsection{Operator anatomy}

\begin{figure}[t]
\centering
\includegraphics[width=\textwidth]{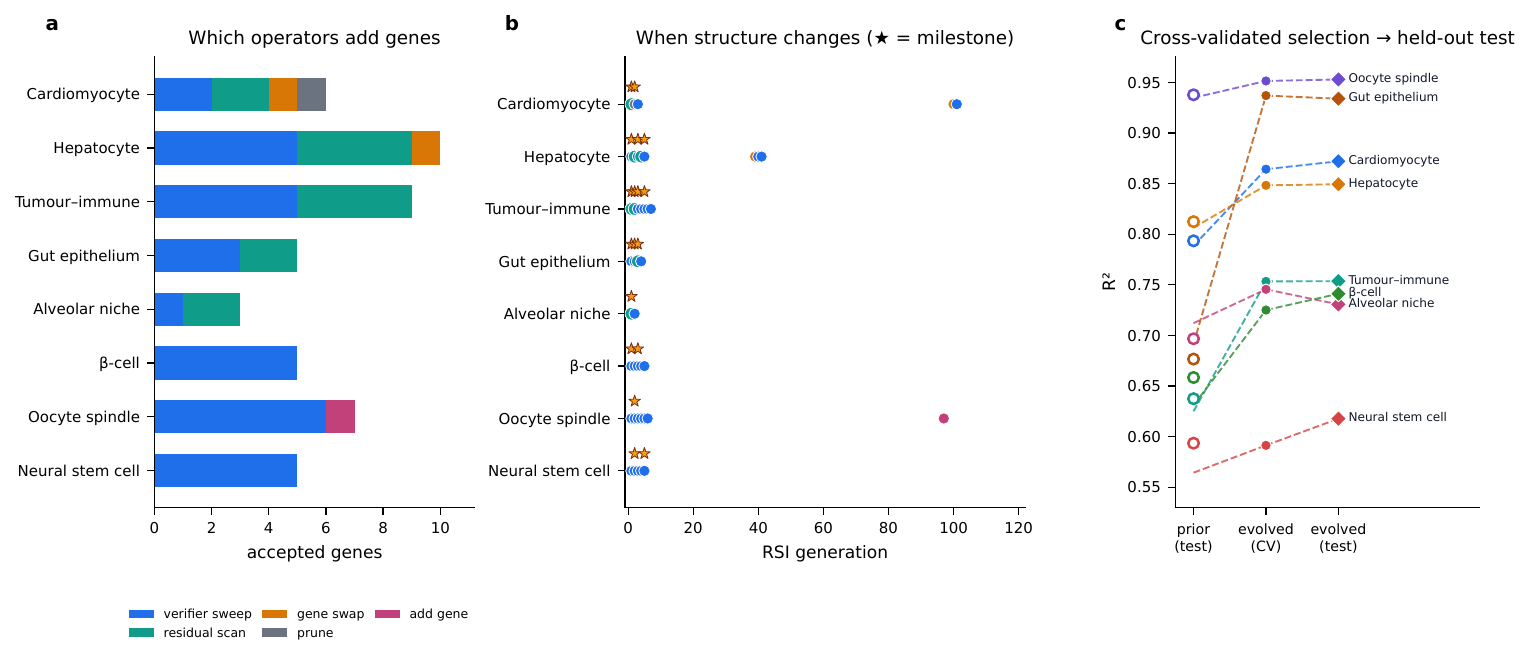}
\caption{Anatomy of the RSI process. (\textbf{a})~Accepted gene additions per organ, coloured by the operator that proposed them. (\textbf{b})~Generation at which each structure change was accepted (dot size scales with the number of genes accepted; colour gives the operator); ★ marks milestones. (\textbf{c})~Prior on the held-out test split (open circle), evolved model scored by cross-validation on the calibration pool (filled circle), and evolved model scored on the held-out test split (diamond).}
\label{fig:process}
\end{figure}

Table~\ref{tab:ops} and Fig.~\ref{fig:process}a--b resolve the 50 accepted gene additions by operator and by generation. The verifier-guided sweep accounts for 32 of 50 accepted additions (64\%), the residual scan for 14 (28\%), gene swap for 2, add-gene for 1 and pruning for 1. The division of labour between the two main operators is clear: the sweep dominates in the organs whose architecture builds additively from a near-linear prior ($\beta$-cell, oocyte, neural stem cell, tumour--immune), while the residual scan supplies the first interaction breakthrough in organs with stronger nonlinearity (cardiomyocyte generation 1, tumour--immune generations 1--2, alveolus generation 1). In the hepatocyte the two alternate: sweep at generations 1, 3 and 5, residual scan at generations 2 and 4. Across all organs, 37 of 43 accepted structural events happen in generations 1--7. The remaining six events form three late episodes: the hepatocyte swap at generation 39 and its two rebuild steps at generations 40--41, the oocyte composite at generation 97, and the cardiomyocyte swap and sweep at generations 100--101. In terms of accepted genes, 44 of 50 enter within the first seven generations; the 120-generation budget provides the late exploration that produces the final architecture in these three organs.

\begin{table}[t]
\centering
\caption{Accepted gene additions by operator in the final runs (R2d). The verifier-guided sweep accounts for 32 of 50 accepted additions. A gene accepted at one generation can later be replaced or pruned, so the final architectures keep 43 genes.}
\label{tab:ops}
\footnotesize
\setlength{\tabcolsep}{4pt}
\begin{tabular}{@{}lrrrrrr@{}}
\toprule
Organ & Sweep & Residual & Swap & Add & Prune & Total \\
\midrule
Cardiomyocyte & 2 & 2 & 1 & -- & 1 & 6 \\
Hepatocyte & 5 & 4 & 1 & -- & -- & 10 \\
Tumour--immune & 5 & 4 & -- & -- & -- & 9 \\
Gut epithelium & 3 & 2 & -- & -- & -- & 5 \\
Alveolar niche & 1 & 2 & -- & -- & -- & 3 \\
$\beta$-cell & 5 & -- & -- & -- & -- & 5 \\
Oocyte spindle & 6 & -- & -- & 1 & -- & 7 \\
Neural stem cell & 5 & -- & -- & -- & -- & 5 \\
\midrule
\multicolumn{1}{@{}l}{Total} & 32 & 14 & 2 & 1 & 1 & 50 \\
\bottomrule
\end{tabular}
\end{table}

Figure~\ref{fig:process}c and Table~\ref{tab:results} show that cross-validated selection and held-out performance agree. The correlation between the cross-validated gain and the held-out gain across the eight organs is $r=0.996$, and the correlation between the final cross-validated and held-out $R^2$ is also $r=0.996$. The cross-validated score is optimistic in two organs (gut by 0.003, alveolus by 0.015) and conservative in the other six (by 0.0002--0.026), with no organ showing a gap larger than 0.03. The verifier inside the loop and the gate outside it therefore rank models in the same way, which is the property that makes the loop trustworthy: proposals are accepted against the same statistic that the held-out gate later confirms.

\subsection{Engine development record}

The final engine is the product of five complete rounds of eight-organ runs, each run independently gated (Table~\ref{tab:rounds}). The record is part of the method and we report it in full.

\textbf{R1: the prior was too weak.} The first engine round used a single small development split as its selection score and a sign-projection step that multiplied each main-effect weight by the raw prior magnitude stored alongside the sign. The raw prior weight magnitude entered the square of the sign, which shrank prior weights to zero on every constrained axis. The resulting priors were far below the linear model's true accuracy (hepatocyte 0.161, $\beta$-cell 0.169, alveolar niche 0.248, neural stem cell 0.304), and the tiers split four A and two B. R1 is listed for provenance only.

\textbf{R2a: the sign-projection fix.} Changing the projection to multiply by $\mathrm{sign}(\text{base\_sign})$ restored the sign-constrained linear prior to its full strength. Prior $R^2$ jumped to 0.812 in the hepatocyte, 0.919 in the oocyte, 0.697 in the alveolus, 0.677 in the gut, 0.658 in the $\beta$-cell, 0.637 in the tumour--immune co-culture, 0.594 in the neural stem cell and 0.508 in the cardiomyocyte. The apparent gains collapsed accordingly: R2a produced one Tier~A organ out of eight where R1 had produced five, and placed cardiomyocyte, oocyte and hepatocyte in Tier~C or D. The verifier was doing its job---the earlier gains had been measured against a broken baseline.

\textbf{R2b: the cross-validated verifier.} Replacing the single development split with 5-fold cross-validation on the train+development pool and selecting the ridge penalty by an inner sweep stabilised the fitness landscape. One-round gains rose in every organ (hepatocyte $+0.031 \to$ 0.843, tumour--immune 0.723, $\beta$-cell 0.740, gut 0.939, neural stem cell 0.618, oocyte 0.947) and the six Tier~A organs of R2a held their tier. The remaining failure was the cardiomyocyte, whose heavy-tailed hazard target dominated by a few extreme scenarios.

\textbf{R2c: verifier-guided sweep and pruning.} Adding the every-generation sweep over all inactive genes and the pruning pass produced the largest structural improvement of the R2 series: tumour--immune 0.723 $\to$ 0.754, and the architectures became sparse and interpretable. The sweep is the operator that turns the first-principles library into the final gene sets.

\textbf{R2d: target and penalty calibration.} The final round re-expressed the cardiomyocyte target as $\log(1+\text{hazard})$, consistent with its multiplicative physics (Section~\ref{sec:fp}), added 8 M-cell threshold terms to its library, and set the oocyte complexity penalty to 0.001. Cardiomyocyte held-out $R^2$ moved from 0.508 (prior) to 0.793 after the prior was scored on the same log target, and the evolved twin reached 0.872. The oocyte prior rose to 0.938 and the evolved twin to 0.953. All eight organs became Tier~A. An auxiliary 160-generation run gave the same architecture quality (tumour--immune 0.755, hepatocyte 0.850), confirming that 120 generations sit on the plateau.

\begin{table*}[t]
\centering
\caption{Engine development record. Each column is a complete 120-generation run of all eight organs with the engine version described in Section~\ref{sec:results}; entries give held-out $R^2$ (prior $\to$ evolved) and the tier obtained. R1 used a shrunken sign-constrained prior (projection bug, see text) and is listed for provenance only; R2a--R2d use the corrected prior.}
\label{tab:rounds}
\footnotesize
\setlength{\tabcolsep}{4pt}
\begin{tabular}{@{}lccccc@{}}
\toprule
 & R1 & R2a & R2b & R2c & R2d (final) \\
 & dev split & dev split & CV verifier & + sweep & + target/penalty \\
\midrule
Cardiomyocyte & 0.454$\to$0.586 (B) & 0.508$\to$0.581 (C) & 0.508$\to$0.548 (C) & 0.508$\to$0.573 (C) & 0.793$\to$0.872 (A) \\
Hepatocyte & 0.161$\to$0.627 (A) & 0.812$\to$0.800 (D) & 0.812$\to$0.843 (A) & 0.812$\to$0.849 (A) & 0.812$\to$0.849 (A) \\
Tumour--immune & 0.310$\to$0.698 (A) & 0.637$\to$0.698 (A) & 0.637$\to$0.723 (A) & 0.637$\to$0.754 (A) & 0.637$\to$0.754 (A) \\
Gut epithelium & 0.378$\to$0.891 (A) & 0.677$\to$0.937 (A) & 0.677$\to$0.939 (A) & 0.677$\to$0.934 (A) & 0.677$\to$0.934 (A) \\
Alveolar niche & 0.248$\to$0.697 (A) & 0.697$\to$0.725 (A) & 0.697$\to$0.731 (A) & 0.697$\to$0.731 (A) & 0.697$\to$0.731 (A) \\
$\beta$-cell & 0.169$\to$0.688 (A) & 0.658$\to$0.725 (A) & 0.658$\to$0.740 (A) & 0.658$\to$0.741 (A) & 0.658$\to$0.741 (A) \\
Oocyte spindle & 0.392$\to$0.823 (A) & 0.919$\to$0.926 (C) & 0.938$\to$0.947 (C) & 0.938$\to$0.947 (C) & 0.938$\to$0.953 (A) \\
Neural stem cell & 0.304$\to$0.510 (B) & 0.594$\to$0.614 (A) & 0.594$\to$0.614 (A) & 0.594$\to$0.618 (A) & 0.594$\to$0.618 (A) \\
\bottomrule
\end{tabular}
\end{table*}

\subsection{Kept genes read back in biophysical language}

\begin{figure}[t]
\centering
\includegraphics[width=\textwidth]{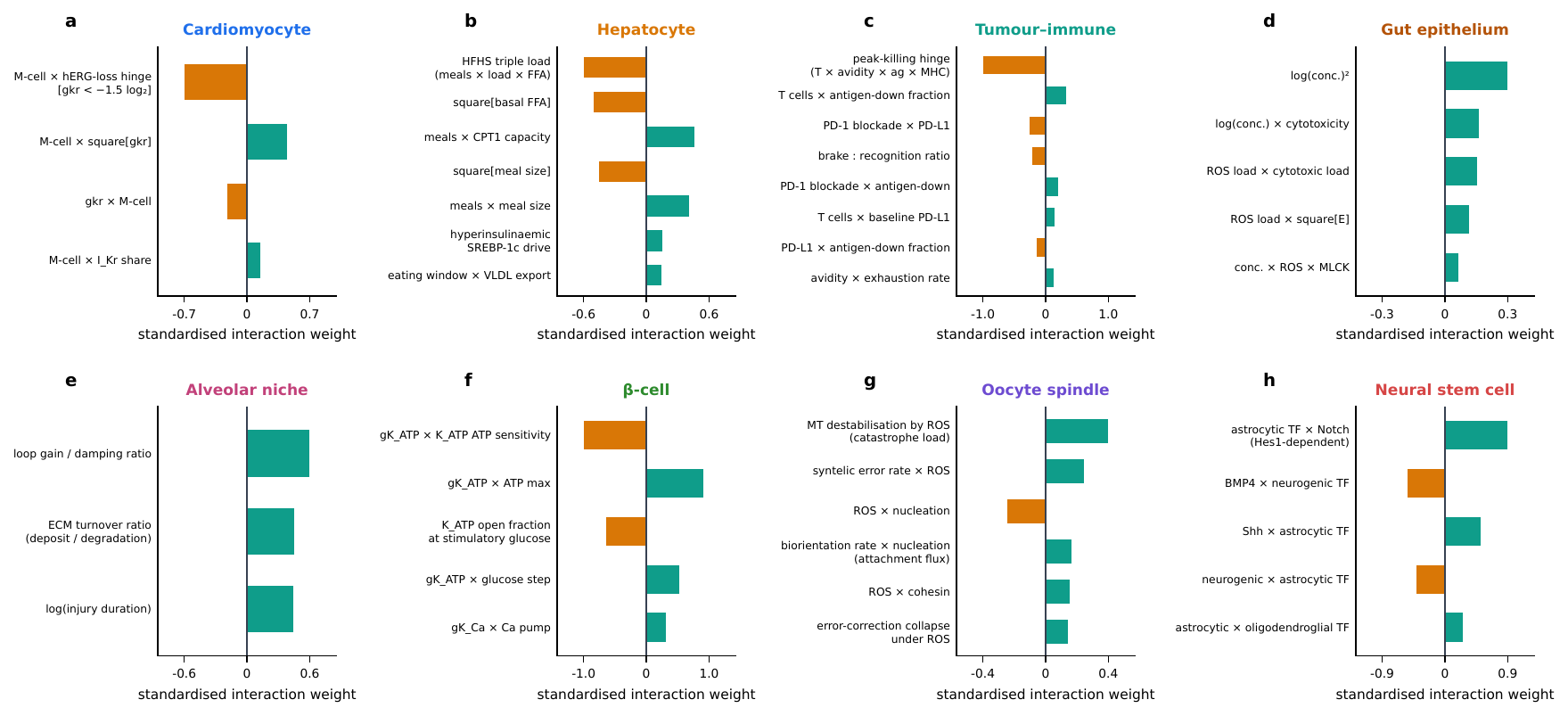}
\caption{Kept interaction genes and their standardised weights in the final evolved twin for each organ. Positive weights (teal) mean the interaction raises the predicted phenotype; negative weights (amber) lower it. Gene names are the library identifiers; the physical reading of each is given in Section~\ref{sec:fp} and Table~\ref{tab:kept}.}
\label{fig:kept}
\end{figure}

Figure~\ref{fig:kept} displays the standardised weight of every kept gene. The gate returns a small number of terms with large, physically coherent weights and suppresses the rest. In the cardiomyocyte the largest weight, $-0.74$, sits on the M-cell $\times$ hERG-loss hinge: once $g_{\mathrm{Kr}}$ falls below $-1.5\;\log_2$ in an M-cell, hazard rises steeply, and the positive square[$g_{\mathrm{Kr}}$] weight ($+0.47$) captures the curvature on the low side of the threshold. In the hepatocyte the largest standardised weight sits on the HFHS triple load ($-0.56$), a first-principles gene, followed by square[basal FFA] ($-0.48$), meals $\times$ CPT1 capacity ($+0.43$) and square[meal size] ($-0.42$): the diurnal load integral enters together with its curvature and with the oxidative capacity that clears it. In the tumour--immune co-culture the peak-killing hinge carries $-0.99$ and the two T-cell supply products $+0.14$ and $+0.32$; the checkpoint and antigen-down products carry the remaining weights. In the $\beta$-cell the two largest weights, $g_{\mathrm{KATP}}\times\mathrm{IC}_{50}$ ($-0.98$) and $g_{\mathrm{KATP}}\times\mathrm{ATP}_{\max}$ ($+0.89$), are the two halves of the same hinge: more K$_{\mathrm{ATP}}$ conductance hurts secretion, while higher ATP sensitivity or higher ATP capacity pulls the channel shut and helps. In the alveolus the loop-gain/damping ratio carries $+0.62$, the largest weight in the organ; in the oocyte every kept gene couples ROS to spindle mechanics or error correction, the largest being microtubule destabilisation ($+0.44$); in the neural stem cell the astrocytic TF $\times$ Notch term carries $+0.85$. Figure~\ref{fig:kept} and Table~\ref{tab:kept} give the full list: 43 genes, 19 from first principles and 24 from the original product and hinge library.

\section{Discussion}
\label{sec:discussion}

\subsection{What first principles contribute}

The eight organs show that a physical derivation is a productive hypothesis generator for the closure of a mechanistic simulator. The first-principles block supplied 218 of 811 candidate genes (27\%), and the held-out gate kept 19 of them among the 43 final genes (44\% of the architecture). The retention rate is more than twice that of the original product/hinge library (8.7\% against 4.0\%), so the derivation concentrates the search on terms that survive out-of-sample validation.

The contribution goes beyond candidate generation. In six of the eight organs the largest-weight kept gene comes from the first-principles block: the loop-gain/damping ratio in the alveolus ($+0.62$), the astrocytic TF $\times$ Notch term in the neural stem cell ($+0.85$), the peak-killing hinge in the tumour--immune co-culture ($-0.99$), the hERG-loss hinge in the cardiomyocyte ($-0.74$), the HFHS triple load in the hepatocyte ($-0.56$) and the ROS-driven microtubule destabilisation in the oocyte ($+0.44$). In the $\beta$-cell the largest weight sits on $g_{\mathrm{KATP}}\times\mathrm{IC}_{50}$ ($-0.98$), and the K$_{\mathrm{ATP}}$ open fraction at stimulatory glucose ($-0.62$) is the second-largest gene and the first accepted; in the gut epithelium the largest weight sits on $\log^2 c$ ($+0.34$), and the first-principles ROS load $\times$ cytotoxic load term ($+0.18$) is the single gene that produces the largest generation-1 gain in the study ($+0.170$). In the hepatocyte the HFHS triple load is both the first gene accepted and the highest-weighted term.

The pattern is consistent across organs: the productive first-principles terms are \emph{dimensionless groups, ratios and threshold hinges}---quantities that combine several perturbation axes into one physical variable. Pure single-axis transformations enter less often; the gate prefers terms whose value changes across the library. This is the formal reason that nondimensionalisation helps: it maps a high-dimensional perturbation space onto the low-dimensional coordinates in which the phenotype's nonlinearity lives.

\subsection{What verifier-gated RSI contributes}

The RSI engine turns a hypothesis library into a sparse, validated architecture with no manual specification of which terms to include. Three features of the process stand out.

\textbf{The verifier-guided sweep is the workhorse.} It accounts for 32 of 50 accepted gene additions and, in four organs ($\beta$-cell, oocyte, neural stem cell, tumour--immune), all or nearly all of the final architecture. Because the sweep evaluates every inactive candidate with the same 5-fold CV statistic, it is exhaustive forward selection at each generation, and its successive picks trace a single mechanism: the $\beta$-cell sweep picks the K$_{\mathrm{ATP}}$ open fraction and then three couplings of the same K$_{\mathrm{ATP}}$ conductance to ATP capacity, ATP sensitivity and the glucose step; the oocyte sweep picks ROS $\times$ nucleation, then microtubule destabilisation, then syntelic error rate $\times$ ROS, then ROS $\times$ cohesin.

\textbf{The residual scan breaks out of the linear basin.} In the cardiomyocyte, tumour--immune co-culture and alveolus the residual scan supplies the first accepted genes, in every case adding two genes in a single generation because the residual correlation surfaces a linear product and its nonlinear partner together (low-$I_{\mathrm{Kr}} \times$ M-cell with the steep hinge; T cells $\times$ antigen-down with killing capacity; $\log$ injury duration with loop-gain/damping). The scan is what allows the loop to start far from the prior's basin in organs where the leading interaction is a product of two already-active axes.

\textbf{The early generations dominate, and the late generations complete.} In all eight organs the first generation accounts for 33--84\% of the total cross-validated gain, and 90\% is reached by generation 5. The remaining budget produces a small number of precision moves that are nonetheless essential to the final architecture: the hepatocyte composite at generation 39 and its rebuild, the oocyte error-correction collapse at generation 97, the cardiomyocyte swap and M-cell $I_{\mathrm{Kr}}$-share sweeping move at generations 100--101. The trajectory is thus a fast structural search followed by a long verification phase in which the sweep periodically re-checks the whole library against the current best genome. The 120-generation budget is well chosen: an auxiliary 160-generation run gave the same result to three decimal places.

\subsection{Why the gate matters, and what the engine development record shows}

The R2 development record is a direct demonstration that a verifier-gated loop is only as good as its verifier. In R2a a sign-projection bug made the prior artificially weak, and the engine appeared to improve hepatocyte $R^2$ from 0.16 to 0.63. After the bug was fixed, the same engine improved the same organ by only 0.037, and the Tier assignment fell from five A to one A. The gate reported the truth in both cases: the R1 and R2a tiers were computed against a mis-specified baseline, and the corrected prior absorbed most of the gain the search had been credited with. The final engine's gains are therefore conservative against a strong, sign-constrained linear baseline; the mean prior $R^2$ is already 0.726, and the RSI gain is on top of that.

The second lesson from the record is that the selection statistic must match the structure of the target. The replacement of a single development split by 5-fold CV raised accepted gains in every organ and made selection stable across generations. The log-re-expression of the cardiomyocyte hazard target addressed a heavy-tailed target in which a handful of scenarios carried most of the squared error; on the log scale the physics is multiplicative and the hinge terms become effective. The oocyte penalty reduction to 0.001 addressed a near-ceiling organ in which the total attainable gain (0.017 CV $R^2$) is smaller than the default penalty for six genes (0.018). Together these changes moved the cardiomyocyte and oocyte from Tier~C to Tier~A and left the other six organs at Tier~A, and each change was made on the calibration pool.

The cross-validated and held-out scores correlate at $r=0.996$ across organs, with gaps of at most 0.03. The gate's probes are equally informative: the permutation false-pass rate is 0.0 across 960 shuffles, and the leakage probe gives a substantial negative $\Delta$ for every organ, meaning that a structure refitted on shuffled training labels scores below the prior on real test labels. These are the signatures of structure learned from feature--label relationships.

\subsection{Reading the evolved twins}

The evolved twins preserve the mechanistic reading of the simulators. Each kept gene is a physical interaction with a sign that matches the underlying mechanism: loss of repolarising $I_{\mathrm{Kr}}$ in M-cells steepens arrhythmic hazard at a threshold near 35\% of nominal conductance; hepatic triglyceride rises with the diurnal load integral and falls with CPT1 oxidative capacity; immune escape rises with the checkpoint and antigen-down brakes and falls with T-cell supply and killing capacity; barrier loss rises with oxidative and cytotoxic co-stress; alveolar fibrosis self-sustains when loop gain exceeds damping and ECM turnover exceeds one; $\beta$-cell secretion is set by K$_{\mathrm{ATP}}$ openness at stimulatory glucose; oocyte aneuploidy rises with ROS-coupled error load and correction collapse; neuronal fate is set by astrocytic Notch/Hes1 tone against neurogenic dosage. The 43 kept genes can be read as a compact, validated list of the interactions that govern each organ's phenotype over the sampled perturbation space, and the weights quantify their relative importance.

The twins also extend to tasks beyond the regression target. The tumour--immune twin ranks 27 state-combination niches in the same order as a fresh agent-based re-test ($\rho=0.951$), the gut twin reproduces the screening rank across 2{,}400 chemicals ($\rho=0.953$), and the classifiers reach AUROCs of 0.991 (cardiomyocyte arrhythmogenesis), 0.958 (alveolar self-sustaining fibrosis) and 0.900 ($\beta$-cell glucose responder). The oocyte and neural stem cell twins are calibrated in probability space (Brier 0.0031 and 0.054; ECE 0.024 and 0.067).

\subsection{Scope and limitations}

The ground truth for this study is the eight simulators themselves. Each library is generated by the simulator, and the twins are evaluated against the simulator's phenotype; the held-out gate therefore measures how faithfully the evolved closure reproduces the mechanistic model over its perturbation space, and the physical interpretation of each kept gene is the interpretation of the corresponding simulator mechanism. The simulators are themselves grounded in published physiology and calibrated to experimental and literature parameters (Section~\ref{sec:methods}), and their details are the subject of the organ-specific literature cited in Section~\ref{sec:fp}.

The prior of the final engine is strong: a sign-constrained linear model on the main-effect axes already reaches mean held-out $R^2$ 0.726, and the RSI gain is measured against it. The gain is large where the closure has strong interaction structure (gut $+0.257$, tumour--immune $+0.116$, $\beta$-cell $+0.083$, cardiomyocyte $+0.079$) and small where the phenotype is close to a linear or smooth function of the perturbation axes (oocyte $+0.015$, neural stem cell $+0.024$, alveolus $+0.034$, hepatocyte $+0.037$). The absolute held-out $R^2$ of the neural stem cell twin is 0.618 because the target is the logit of neuron probability, which is nearly bimodal in the simulator.

The engines' parameters were re-parameterised per organ on the calibration pool: a lower complexity penalty for the oocyte, a log-transformed hazard target and 8 extra M-cell threshold candidates for the cardiomyocyte, and organ-specific candidate libraries throughout. All eight organs share the same loop, operators, verifier and gate; the per-organ settings are recorded in the configuration of each run and were not tuned on the held-out split.

The bootstrap prediction intervals from the 40-member ensemble are narrow and their empirical 90\% coverage is 0.13--0.36 across the regression organs; they quantify parametric uncertainty, while the total predictive uncertainty of the twin includes the architecture-selection step and the simulator's own stochasticity. The oocyte and neural stem cell simulators are stochastic at the cell level (200 oocytes per condition; 80 virtual cells per library scenario), and the twin predicts the expected phenotype over that stochasticity.

The RSI engine searches a fixed, finite hypothesis library: it evolves which candidate interaction genes are active and their weights, and it draws every functional form from the library. The first-principles derivation is what determines whether the leading interaction appears in the library at all, and the derivations in Section~\ref{sec:fp} put the leading interaction in reach for all eight organs: the largest-weight gene in six of the eight final architectures comes from this block, and the first-principles block contains the top-weighted gene or the first accepted gene in the remaining two.

\subsection{Outlook}

The eight virtual organs are the first rungs of a longer ladder toward a virtual personalised organ system. The same loop---state the physical principle, derive the dimensionless closure variables, let a verifier-gated RSI engine select and weight the interaction genes, gate on held-out data with permutation and leakage probes---applies to any mechanistic simulator with a phenotype library. As organ-level simulators are coupled (cardio--hepatic drug safety, tumour--liver--immune pharmacokinetics, lung--immune--fibrosis), the evolved twins provide interpretable, validated surrogates for the multi-organ and eventually whole-brain scale of virtual life. The full record of all generations, operators, milestones and weights is available in the repository and on the public dashboard, so every step of the improvement process can be inspected and reproduced.

\section{Methods}
\label{sec:methods}

\subsection{General design}

Each virtual organ consists of three layers: (i) a mechanistic simulator that maps a perturbation vector to a phenotype from a stated physical principle; (ii) a perturbation library that samples the simulator over the axes relevant to that organ, producing paired inputs and phenotypes; and (iii) a structured twin evolved by the verifier-gated RSI engine on 70\% of the library and evaluated once on the held-out 30\%. The library is split by a fixed random permutation with seed 20261215 for organ 1 and consecutive seeds 20261216--20261222 for organs 2--8; the same split is used by prior, evolved model and gate. All eight runs use the same engine (Section~\ref{sec:engine}) with 120 generations, 28 mutation candidates per generation, archive size 8, K$_{\mathrm{cross}}=5$ CV folds, ridge grid $\{10^{-3},10^{-2},10^{-1},1\}$, complexity penalty $\gamma=0.003$ (0.001 for the oocyte), acceptance tolerance $10^{-4}$, milestone threshold 0.01, 40-member bootstrap ensemble, 2{,}000-resample paired-bootstrap gate, 120 label permutations and a leakage tolerance of 0.05 $R^2$ (0.03 AUROC-equivalent for classifiers). Runs take 6--53 s per organ once the simulator library is cached. The code is in \texttt{core/rsi.py} and \texttt{core/twin.py}; the eight organ directories contain the simulators, libraries, \texttt{run\_rsi.py} scripts and result files.

\subsection{Cardiomyocyte simulator}

The simulator integrates the O'Hara--Rudy ventricular myocyte model \citep{ord} (41 states) with a forward Euler scheme at $\dd t = 0.002$ ms for three beats at a paced cycle length. Fifteen channel and Ca-handling conductances (including $g_{\mathrm{Kr}}$, $g_{\mathrm{Ks}}$, $g_{\mathrm{K1}}$, $g_{\mathrm{CaL}}$, $g_{\mathrm{Na}}$, $g_{\mathrm{NaL}}$, $g_{\mathrm{to}}$, RyR2, SERCA2a and Na$^+$/Ca$^{2+}$ exchange) are scaled by multipliers; three cell types (endocardial, epicardial, M-cell; 344, 722 and 734 library scenarios) and cycle lengths $\{1500, 1500, 1000, 1000, 2000\}$ ms are sampled. The perturbation library has 1{,}800 scenarios and 18 main axes. In 62\% of scenarios one or two repolarisation channels ($g_{\mathrm{Kr}}$, $g_{\mathrm{Ks}}$, $g_{\mathrm{K1}}$) are reduced by a $\log_2$ multiplier drawn from $U(0.5, 4.2)$, plus one or two random channel perturbations. The phenotype is a hazard index
\begin{align}
\text{hazard} ={}& \text{prolongation} + 0.25\,(\mathrm{APD}/420)^2 + 0.9\,(1-e^{-\mathrm{EAD}_{\mathrm{amp}}/4}) + 0.3\,\mathbf{1}_{\mathrm{EAD}>0} \nonumber\\
& + 1.5\,\mathbf{1}_{\mathrm{ectopic}} + 0.004\max(0,\text{tri}-80) + 0.4\,\text{shortening},
\end{align}
where prolongation $= \max(0,(\mathrm{APD}-420)/100)$ and shortening $= \max(0,(150-\mathrm{APD})/150)$; the arrhythmia label is EAD or ectopic beat or APD $> 480$ ms. The twin target is $\log(1+\text{hazard})$.

\subsection{Hepatocyte simulator}

The hepatocyte model is a six-pool ODE system (glucose-6-phosphate, ACC/malonyl-CoA, triglyceride droplet, ROS, fatty acyl-CoA and VLDL) with 22 parameters, integrated by fourth-order Runge--Kutta at $\dd t=0.25$ min over 24 h of pre-equilibration and 3 days of simulated diet, reading the phenotype at day 3--4 ($t\ge 2880$ min). The target is $\log(\text{balance}+1)$, where balance is the time-averaged triglyceride. The 17 sampled axes are meal number (integer 1--6), meal size (3--18), eating window (0.12--0.9), meal phase (0--0.8), basal FFA (0.1--1.0), FFA pulse (0--0.45), insulin gain (0.8--3.0), insulin sensitivity (0.4--1.2), SREBP/ChREBP (0.5--1.6), ACC (0.5--1.4), FAS (0.6--1.6), CPT1 (0.4--1.5), ATGL (0.1--0.45), VLDL export (0.1--0.4), PFK (1.8--4.5) and gluconeogenesis (0.3--1.4). The library has 1{,}200 scenarios.

\subsection{Tumour--immune simulator}

The tumour--immune simulator is an agent-based co-culture of tumour cells in five phenotypic states (proliferating, stem-like, antigen-down, immunosuppressive, mesenchymal) and CD8$^+$ T cells with activity and exhaustion states, integrated for 72 h and averaged over three seeds per scenario. Recognition is avidity $\times$ MHC-I $\times$ state-MHC factor $\times$ antigen presence; the checkpoint brake is PD-L1 $\times$ state factor $\times(1-0.92\,\text{block})$; killing releases IFN-$\gamma$, which feeds back on PD-L1; TGF-$\beta$ suppresses killing. The readout is an immune-escape index. The 19 parameters yield 16 input axes: tumour burden $\{60,120,200\}$, T-cell number $\{5,10,20,30,40,60,80,120\}$, avidity 0.15--1.0, PD-1 blockade $\{0,0,0,0.3,0.6,0.9,1.0\}$, IFN-$\gamma$ 0.2--2.0, TGF-$\beta$ 0--1.5, PD-L1 0.1--1.3, MHC-I 0.2--1.2, exhaustion 0.1--0.95, antigen 0.1--1.0, stress 0--1, Dirichlet state composition and kill rate 0.5--1.3. The library has 3{,}000 scenarios. A separate 27-niche agent-based re-test over state combinations is used to check niche ranking ($\rho=0.951$).

\subsection{Gut epithelium simulator}

The gut model is a seven-pool tight-junction ODE system (claudin, occludin, ZO-1, claudin-2, MLCK, ROS and viability) with 23 parameters, integrated by RK4 at $\dd t=0.05$ h over 24 h warm-up, 24 h exposure and washout to 48 h. TEER is computed from the paracellular gate
\begin{equation}
R_{\mathrm{par}} = \frac{R_{\mathrm{base}}}{\mathrm{Cldn}\cdot\mathrm{Occ}\cdot\sqrt{\mathrm{ZO\text{-}1}}/(1+\alpha\,\mathrm{Cldn2})\cdot\mathrm{Via}},
\end{equation}
and the target is $y = -\log(\text{nadir\_pct})$ with nadir clipped to $[0.5,100]$. The library contains 2{,}400 virtual chemicals with 12 axes: $\log$ concentration $-1.0$--0.3, ROS and MLCK potency lognormal ($\sigma=0.55$), pore induction 0--2.5, cytotoxicity lognormal ($-0.6,0.8$) and internal turnover parameters. Screening rank is evaluated over all 2{,}400 chemicals.

\subsection{Alveolar niche simulator}

The alveolar niche is a four-variable ODE (injured epithelium $E$, TGF-$\beta$ $T$, myofibroblasts $M$ and collagen/ECM $C$) with 24 parameters, integrated by RK4 at $\dd t=0.01$ d for 28 days. The target is $\log(\text{clip}(C_{\mathrm{end}}, 0.05, 20))$; a scenario is flagged self-sustaining when $C_{\mathrm{off}}>0.5$ and $C_{\mathrm{off}}>0.85\,C_{\mathrm{end}}$ after withdrawal of injury. The 3{,}600 virtual patient circuits sample injury amplitude 0.1--1.0, injury duration loguniform 0.25--6 d, and lognormal gains for the remaining circuit parameters. Seven intervention targets (autocrine blockade, myofibroblast apoptosis, MMP degradation, TGF-$\beta$ clearance, epithelial TGF-$\beta$ block, epithelial regeneration, stiffness mechanotransduction) are used for the breakpoint readout.

\subsection{$\beta$-cell simulator}

The $\beta$-cell is a nine-state modified Magnus--Keizer model \citep{magnus_keizer} (membrane potential $V$, K$_{\mathrm{ATP}}$ activation $n$, K$_{\mathrm{Ca}}$ activation, Ca$^{2+}$ inactivation, cytosolic Ca$^{2+}$, ATP and glucose pools) coupled to biphasic exocytosis (readily-releasable pool, recruitment, potentiation), with 30 parameters. Cells are warmed for 5 min and stepped from 5 to 11 mM glucose for 60 min. The target is a secretion fitness combining $\log$ output, first-phase secretion and a pulsatility penalty. The 2{,}400 scenarios sample parameters around nominal values (K$_{\mathrm{ATP}}$ conductance, Ca$^{2+}$ conductance, K$_{\mathrm{dr}}$, K$_{\mathrm{Ca}}$, Ca$^{2+}$ pump, ATP$_{\max}$, IC$_{50}$, RRP, recruitment, potentiation, basal and step glucose, glucokinase). A cell is a glucose responder when secretion fold $>1.8$ and variability $>2$.

\subsection{Oocyte spindle simulator}

The oocyte model couples a mechanochemical spindle module to a stochastic kinetochore attachment state machine. Microtubule mass is $M = \mathrm{mt}_0\cdot\text{nuc}/(1+\mathrm{cata}(0.35+0.75\,\mathrm{ROS})+0.25\,\mathrm{ROS}^2)$, length $L$ is set by Eg5 against dynein, and tension is $\tau = f(M)f(L)\cdot\text{cohesin}\cdot(1-0.22\,\mathrm{ROS})(1+\text{tension\_gain})$. Kinetochores occupy states unattached, monotelic, syntelic, merotelic and amphitelic, with Aurora B correction $k_{\mathrm{corr}}\cdot\text{Aurora}\cdot(1-0.18\,\mathrm{ROS})$ and a SAC release time $\tau_{\mathrm{sac}}$. Each condition simulates 200 oocytes; the target is the logit of the aneuploidy probability. The 2{,}400 conditions sample ROS 0--1.9, lognormal multipliers on nucleation, catastrophe, Eg5, dynein, Aurora, SAC, attachment, biorientation, syntelic, merotelic, correction and error rates, initial length and microtubule number, cohesin $N(1,0.15)$ clipped, SAC release time 0.35--0.75, lagging probability 0.25--0.8 and tension gain 0--0.6.

\subsection{Neural stem cell simulator}

The neural stem cell model is a four-module gene-regulatory network (progenitor: Sox2/Hes1/Pax6; neuronal: Neurog2/NeuroD1/Tbr1; astrocytic: Sox9/Nfia/Gfap; oligodendroglial: Olig2/Sox10) with Hill-2 self-activation, morphogen priming (Wnt, Shh, BMP4, Notch, FGF, TH, IL-6) and winner-take-all cross-inhibition, with transcription-factor dosage multipliers. Each library scenario simulates 80 virtual cells with 20\% heterogeneity over 60 h ($\dd t=0.02$ h). The target is the logit neuronal fraction. The 3{,}200 scenarios sample morphogens $U(0,1.2)$ (TH 0--0.8, IL-6 0--1.0), TF dosages lognormal ($\sigma=0.35$) and inhibition gains $U(0.4,1.6)$; the screening curves use 160 cells per condition.

\subsection{Candidate libraries}

Every organ's interaction library is built from three sources: pairwise products, squares and hinges of the main-effect axes (original candidates); terms derived from the organ's physical principle (Section~\ref{sec:fp}); and, for the cardiomyocyte in the final round, eight M-cell hERG-threshold terms. Library sizes are 219, 68, 85, 56, 99, 91, 99 and 94 candidate genes (811 in total), of which 45, 23, 23, 24, 25, 25, 25 and 28 (218 in total) are first-principles terms. Each candidate term is standardised on the calibration pool and enters the twin through Eq.~\eqref{eq:twin}.

\subsection{Twin, verifier and gate}

The twin is defined in Eq.~\eqref{eq:twin} \citep{ridge}. Main-effect sign priors are enforced by projection after every mutation: weights on constrained axes keep the prior sign and are clipped to the non-negative magnitude in that direction, and weights on unconstrained axes are free within $\pm 8$. The complexity of a genome is its number of active interaction genes. The verifier is 5-fold cross-validated $R^2$ on the calibration pool; for each fold and gene set, ridge regression is fitted in closed form on four folds and scored on the fifth, with the ridge penalty chosen by an inner sweep over $\{10^{-3},10^{-2},10^{-1},1\}$. Proposal fitness is $\widehat{R}^2_{\mathrm{CV}}(g)-\gamma|g|$. After the loop, a 40-member bootstrap ensemble of the selected architecture is fitted on the training split, and the ensemble mean predicts the held-out test split. The gate compares per-scenario squared errors of the evolved and prior predictions by paired bootstrap \citep{bootstrap} with 2{,}000 resamples; $\Delta R^2$ is the mean squared-error difference divided by the test-set variance of the phenotype, and the 95\% interval is the percentile interval of the bootstrap distribution rescaled the same way. The label-permutation probe reruns the gate on 120 shuffled test-label vectors with 300 bootstrap resamples each and reports the fraction of shuffles that would pass; the leakage probe refits the evolved architecture on shuffled training labels and flags a held-out advantage over the prior above 0.05 $R^2$. Tiers are defined in Section~\ref{sec:engine}. Calibration diagnostics (Brier score, expected calibration error, 90\% interval coverage) are computed on the held-out split.

\subsection{Reproducibility and data availability}

The code, simulator libraries, RSI logs, result files, figures and the live dashboard are openly available at \url{https://github.com/ww20hust/virtual-organ-atlas}; the dashboard is at \url{https://ww20hust.github.io/virtual-organ-atlas/}. The paper's figure and table scripts are in \texttt{paper/scripts/}, and the generated source data for the summary tables are in \texttt{paper/data/}. All results reported here come from the final engine round (R2d) with seeds 20261215--20261222; the engine development rounds of Table~\ref{tab:rounds} are archived in the repository.

\bibliographystyle{plainnat}
\bibliography{refs}

\end{document}